\documentclass[fleqn,usenatbib]{mnras}
\usepackage{amsmath,placeins,capt-of,needspace}
\usepackage{newtxtext,newtxmath}
\usepackage[T1]{fontenc}
\usepackage{graphicx,bm,booktabs,longtable,pdflscape,xcolor,orcidlink,hyperref,lastpage}

\hypersetup{hypertexnames=false}
\newcommand{\Msun}{M_{\odot}}
\newcommand{\Mej}{M_{\rm ej}}
\newcommand{\Mni}{M_{\rm Ni}}
\newcommand{\Esn}{E_{\rm SN}}
\newcommand{\program}[1]{\textsc{#1}}
\newcommand{\citeg}[1]{\citep[e.g.,][]{#1}}

\defcitealias{SarinAlvey_inprep}{Sarin \& Alvey, in prep.}

\title[Physical inference with flexible SEDs]{Physical inference of superluminous supernovae with energy-conserving flexible spectral energy distributions}

\author[N.~Sarin et al.]{Nikhil Sarin$^{1,2}$\orcidlink{0000-0003-2700-1030}\thanks{E-mail: nsarin.astro@gmail.com}, 
Yuval Ribak$^{1,2}$, Matthew Grayling$^{1,2}$\orcidlink{0000-0002-6741-983X}, 
Steve Schulze$^{3}$\orcidlink{0000-0001-6797-1889}\\
$^{1}$Kavli Institute for Cosmology, University of Cambridge, Madingley Road, Cambridge CB3 0HA, UK\\
$^{2}$Institute of Astronomy, University of Cambridge, Madingley Road, Cambridge CB3 0HA, UK\\
$^{3}$Department of Particle Physics and Astrophysics, Weizmann Institute of Science, 234 Herzl St, 76100 Rehovot, Israel}

\date{Accepted XXX. Received YYY; in original form ZZZ}

\pubyear{\the\year{}}

\usepackage{placeins}

\begin{document}
\label{firstpage}
\pagerange{\pageref{firstpage}--\pageref{LastPage}}
\maketitle
\begin{abstract}
The power sources of superluminous supernovae remain uncertain. Photometric observations can help distinguish them, but their interpretation is sensitive to the underlying bolometric model and how that bolometric luminosity is mapped to observed colours. Here, we apply a data-driven energy-conserving spectral framework to jointly infer explosion physics and spectral evolution. We fit the photometry and spectra of SN~2015bn together, reconstructing emission and absorption structure and predicting spectra excluded from the fit. We then analyse 154 superluminous supernovae with magnetar-plus-nickel, one-zone radioactive and structured circumstellar-interaction models. At fixed magnetar physics and physical priors, a flexible spectral energy distribution (SED) is favoured over a cutoff blackbody in 144 objects. For a typical object, spectral freedom increases the inferred ejecta mass by 32$\%$, doubles its fractional uncertainty and raises the initial explosion energy by $0.59$ dex. With the same flexible spectral prescription, interaction has the highest evidence in 88 objects and magnetar heating in 66; none of the objects favour radioactivity. Finally, a joint fit to SN~2017gci reproduces multiple photometric features and the optical spectra with a smoothly declining bolometric luminosity. Spectral evolution can therefore produce bumps without corresponding structure in the bolometric luminosity. These results show why spectral assumptions matter both for inferring the engines of superluminous supernovae and for interpreting their light-curve structure.
\end{abstract}

\section{Introduction}\label{sec:intro}
The power source of superluminous supernovae (SLSNe) remains an open question. Radioactive-decay models~\citep{Arnett1982} require uncomfortably large nickel masses compared to expectations for ordinary core-collapse supernovae to supply SLSN luminosities~\citep{Chen2023}. Additional power can come from the spin-down of a rapidly rotating magnetar~\citep{Kasen2010,Woosley2010} or from interaction between the ejecta and circumstellar material (CSM)~\citep{SmithMcCray2007,Chatzopoulos2012,Chen2023}. These mechanisms imply different explosions and progenitors, yet can produce similar multiband light curves. Determining which explanation is supported by the observations requires models that describe both how energy is released and how it emerges across wavelength.

Physical modelling of SLSN light curves has already provided constraints on their ejecta and central engines. \citet{Nicholl2017} fitted multicolour observations with magnetar models and \citet{Blanchard2020} used inferred ejecta masses and spins to investigate progenitor angular momentum. More recently, \citet{Gomez2024} assembled a catalogue of 262 objects and modelled their light curves with magnetar and radioactive heating. Such inferences depend on the adopted physics in the model as well as the spectral prescription. A magnetar can accelerate its ejecta while supplying the luminosity~\citep{Yu2013, SuzukiHydro2021, sarin2022}. Moreover, the spin-down can depart from the vacuum dipole law as the magnetosphere and the torques on the star evolve~\citep{Melatos1997,LanderJones2020}.
The sample analyses discussed above assumed constant ejecta velocity and dipole spin-down and relaxing these assumptions changes the predicted light curves and their physical interpretation~\citep{Omand2024}.
However, the bolometric model is only one ingredient in analyses of observations, which are rarely (if ever) dense enough to accurately measure bolometric luminosity. In such cases we are increasingly sensitive to assumptions about how the bolometric light is distributed across wavelength, i.e., a spectral energy distribution (SED). 

\citet{Chomiuk2011} found that SLSN spectra turn over in the UV and fitted blackbodies redward of $3000$~\AA. Many light-curve analyses account for this suppression with a cutoff blackbody that approximates UV line blanketing~\citep{Nicholl2017}.
Below a rest-frame wavelength of $3000$~\AA, the blackbody flux is multiplied by wavelength divided by $3000$~\AA, giving a linear suppression towards shorter wavelengths. The spectrum is then renormalised so that its integral retains the bolometric luminosity.
The cutoff blackbody provides a satisfactory match to continuum spectra of some SLSNe but becomes increasingly inadequate as the SN moves towards the nebular phase and can poorly reproduce broad filters that overlap considerably with features seen in the spectra. This misspecification of the SED creates many downstream effects that can be difficult to diagnose. For example, if this prescription assigns the wrong fraction of the luminosity to the observed bands, the fit can compensate by changing the explosion parameters or host extinction. A change in the inferred mass or engine energy may therefore reflect a spectral assumption rather than a difference in the underlying explosion. The same issue affects the interpretation of light-curve structure: a band can brighten because a larger fraction of the available luminosity emerges there, without an increase in bolometric power. The ideal-world approach to solving this problem would be to use radiation-hydrodynamical simulations to provide a prediction of the evolving SED. However, such simulations are far too expensive to be practical for inference without a surrogate model~\citeg{sarin2025_typeII}.

A different way to address this problem is to infer the spectral distribution alongside the physical luminosity while requiring the spectrum to integrate to that luminosity. Recent advances driven by GPUs in transient inference~(\citealp{Grayling2026}; \citetalias{SarinAlvey_inprep}) now make this practical. In companion work on Type Ia supernovae, \citet{SarinIaPopulation} use this separation to learn spectral evolution around the \citet{Hsiao2007} template from Carnegie Supernova Project photometry and infer a physical population for application to ZTF. The template and population training supply shared information for individual events. An earlier analysis of the same ZTF sample found different nickel-mass scales from fits with a wavelength-dependent photosphere and from pseudo-bolometric light curves~\citep{Sarin2026_ia_ztf}.
Here, we use the same energy-normalisation principle to address different questions: how spectral assumptions affect SLSN explosion properties, which power sources remain favoured when given common spectral freedom, and whether spectral evolution can account for photometric bumps. Unlike the Type Ia analyses, we infer each object's spectrum independently around a thermal reference, with a common prior family rather than a learned population SED as it is less clear how intrinsically diverse SLSNe are compared to Type Ia SNe. Our implementation builds on the transient models and inference framework in \program{Redback}~\citep{Sarin2024}, with GPU-accelerated evaluation and sampling in \program{redback-jax}.

We first apply this framework to jointly analyse the photometry and spectroscopy of SN~2015bn~\citep{Nicholl2016}, highlighting their combined power to constrain features in the spectrum and the overall photometric evolution. We also test predictions for spectra deliberately withheld from the analysis. This could in principle be used to provide constraints on the emergence time of features that are otherwise not discernible without a high-cadence spectral sequence. We then apply the framework to 154 gold-sample SLSNe from \citet{Gomez2024}, comparing a magnetar-plus-nickel model under cutoff and flexible spectral prescriptions, and comparing magnetar, radioactive and circumstellar-interaction models under the same flexible prescription. Physical and spectral parameters are inferred together, preserving their correlations. Finally, with SN~2017gci~\citep{Fiore2021} we test whether its observed bumps require features in the bolometric light curve or can arise from spectral redistribution. This paper is structured as follows. Section~\ref{sec:framework} describes the physical and spectral models and inference. We present the joint SN~2015bn fit in Section~\ref{sec:2015bn}, and the sample and comparison of spectral prescriptions in Section~\ref{sec:sample}. Section~\ref{sec:engines} compares power sources, their inferred physical properties and the spectral information supplied by the observations. Section~\ref{sec:bumps} tests spectral redistribution in SN~2017gci. In Section~\ref{sec:discussion} we discuss the implications for progenitors and circumstellar environments. We conclude in Section~\ref{sec:conclusions}.

\section{Framework}\label{sec:framework}
\subsection{Bolometric luminosity and spectral evolution}
A physical model for a transient typically predicts its bolometric luminosity. To compare it with observations we also need to know how that luminosity is distributed across wavelength. We infer this distribution together with the physical parameters. Following the separation used in the Type Ia analysis of \citet{SarinIaPopulation}, we write the luminosity per unit wavelength at rest-frame time $t$ as
\begin{equation}\label{eq:decomposition}
L_\lambda(t,\lambda)=L_{\rm bol}(t)S_\lambda(t,\lambda),
\qquad \int S_\lambda(t,\lambda)\,\mathrm d\lambda=1.
\end{equation}
Here $L_{\rm bol}$ is the bolometric luminosity, $L_\lambda$ is the luminosity per unit wavelength, and $S_\lambda$ describes its spectral distribution. Normalising over $100$--$100\,000$~\AA\ allows the spectrum to redistribute the luminosity without adding energy. The Ia analysis~\citep{SarinIaPopulation} learns departures from the empirical Hsiao template~\citep{Hsiao2007}, using quasi-bolometric fits and population training to constrain the spectral evolution. For each SLSN, we instead take the temperature implied by its luminosity and expansion as a reference and infer departures from it.

We build the spectrum in three steps. First, we calculate a thermal reference from the luminosity and expansion predicted by the physical model. Its temperature is $T(t)=T_{\rm ph}(t)\exp(\delta_T)$, where $T_{\rm ph}$ includes a sampled temperature floor and $\delta_T$ allows a small departure from the photospheric relation. Second, we allow the spectrum to depart smoothly from a UV-suppressed blackbody:
\begin{align}\label{eq:sed}
q_\lambda(t,\lambda)&=B_\lambda[T(t)]\min\!\left(1,\frac{\lambda}{3000\,\text{\AA}}\right)e^{D(t,\lambda)},\\
\widetilde S_\lambda&=q_\lambda/\int q_\lambda\,\mathrm d\lambda.\nonumber
\end{align}
Here $B_\lambda$ is the Planck function. We fix the reference break at $3000$\,\AA\ with linear UV suppression, and use $D$ to infer departures from that reference, including in the UV. Positive values raise the relative emission in a spectral region and negative values suppress it. We infer this evolution with 15 coefficients spanning time and wavelength, together with separate UV and infrared tail terms. For the catalogue we bound the log-deformation between $-\ln2$ and $+\ln2$ before normalisation. This allows the colours to change while keeping the spectrum close to the physical temperature reference.

Photometry cannot determine how much energy emerges outside the observed bands. We therefore also specify a prior for the unobserved far UV and infrared. We mix $\widetilde S_\lambda$ with a normalised thermal reference to limit the luminosity below $1000$~\AA\ to $1\%$ and above $25\,000$~\AA\ to $10\%$. These prior limits still allow considerable variation in the poorly observed $1000$--$2500$~\AA\ region, whose contribution we examine in Section~\ref{sec:uv-sensitivity}.

We fit the physical parameters, spectral coefficients and host extinction together, so that uncertainty in the spectrum propagates into the explosion properties. Photometry constrains the luminosity integrated through each filter, while spectra also constrain emission and absorption structure within those bands. To describe this finer structure we add a correlated spectral-feature field for the individual joint fits. SN~2015bn uses 1280 spectral coefficients with characteristic scales of 20 days and 80~\AA; the SN~2017gci experiment uses a similarly detailed representation with smooth empirical bolometric power. The 154-event catalogue uses the broad SED without these additional features. Appendix~\ref{app:priors} specifies the basis functions and priors for each application.

The cutoff comparison uses $q_\lambda=B_\lambda[T_{\rm ph}(t)]\min[1,(\lambda/\lambda_c)^{\alpha_{\rm UV}}]$, normalised on a 512-point grid spanning $100$--$60\,000$\,\AA. This model has no deformation $D$, so we fit the cutoff wavelength and exponent directly, with $\lambda_c\sim\mathcal U(1500,7000)$\,\AA\ and $\alpha_{\rm UV}\sim\mathcal U(0,3)$. Its photospheric temperature follows the bolometric luminosity and expansion, with a free floor between 1000 and 8000\,K. The flexible model permits a bounded deformation and a small temperature offset around that relation. The comparison tests the combined spectral and photospheric prescription.

\subsection{Observations and likelihood}
For luminosity distance $d_L$, redshift $z$ and rest-frame host attenuation $A_\lambda$, the predicted observer-frame flux density per unit wavelength is
\begin{equation}\label{eq:observedflux}
f_{\lambda_{\rm o}}(t_{\rm o},\lambda_{\rm o})=
\frac{L_{\rm bol}(t)S_\lambda(t,\lambda)}{4\pi d_L^2(1+z)}
10^{-0.4 A_\lambda},
\end{equation}
where $t_{\rm o}$ and $\lambda_{\rm o}$ are observer-frame time and wavelength, $t_0$ is the explosion date, $t=(t_{\rm o}-t_0)/(1+z)$ and $\lambda=\lambda_{\rm o}/(1+z)$. We model host attenuation along the line of sight to the point source, using the extinction law of \citet{Fitzpatrick1999} with $R_V=3.1$ and a free $A_V$. This is distinct from an attenuation curve for the integrated light of a galaxy, which also averages over the relative distribution of stars and dust~\citep{Calzetti2001}. To predict the photometry we integrate this attenuated spectrum through the actual filter transmission curves. This accounts for spectral structure within each band. With known bandpasses and magnitude systems, modelling the data in their observed bands accounts for the redshift and instrument differences addressed by $K$- and $S$-corrections~\citep{Stritzinger2002}. Uncertainty in the SED propagates into the physical parameters, including at epochs without spectra.

The photometric likelihood is Gaussian in the flux density averaged over each filter. We convert each observed AB magnitude $m_j$ to $F_j=F_{\rm AB}10^{-0.4m_j}$ and propagate its adopted uncertainty as $\sigma_{F,j}=(\ln10/2.5)F_j\sigma_{m,j}$. Here $F_{\rm AB}=3631$ Jy is the AB zero point and $j$ indexes measurements. For model flux density $\widehat F_j$,
\begin{equation}\label{eq:photlike}
\ln\mathcal L_{\rm phot}=-\frac{1}{2}\sum_j
\frac{(F_j-\widehat F_j)^2}{\sigma_{F,j}^2}+C(d).
\end{equation}
Here $C(d)=-\sum_j\ln(\sqrt{2\pi}\sigma_{F,j})$ is the Gaussian normalisation.
We add a propagated 0.05\,mag uncertainty in quadrature to the reported errors, $\sigma_{F,j}^2=\sigma_{F,j,{\rm reported}}^2+[(\ln10/2.5)(0.05)F_j]^2$, and use the foreground-corrected magnitudes supplied in the compiled data~\citep{Gomez2024}.
We exclude upper limits and measurements without an identifiable filter or magnitude system. For Vega measurements, we use bandpass-integrated Vega/AB zero-point ratios for UVOT and tabulated zero points for the other filters; filter responses are handled through \program{sncosmo}~\citep{Barbary2016}.

Spectra resolve features that photometry averages over, but their flux calibration need not be as accurate as the photometry. We allow each spectrum an uncertain scale and colour tilt so that calibration differences are not forced into the inferred spectral evolution. At spectral epoch $s$, we model logarithmic fluxes by
\begin{equation}\label{eq:specmodel}
\widehat\ell_{sk}=\ln f_{\lambda,sk}+a_s+b_s\ln(\lambda_k/\lambda_{{\rm piv},s}),
\end{equation}
with variance $v_{sk}=\sigma_{\ell,sk}^2+\exp(2j_s)$. The spectrum likelihood is
\begin{equation}\label{eq:speclike}
\ln\mathcal L_{\rm spec}=-\frac{1}{2}\sum_{s,k}
\left[\frac{(\ell_{sk}-\widehat\ell_{sk})^2}{v_{sk}}
+\ln(2\pi v_{sk})\right].
\end{equation}
Here $s$ indexes spectra and $k$ their retained wavelength samples; $\ell_{sk}$ is the measured logarithmic flux and $f_{\lambda,sk}$ is the prediction from equation~(\ref{eq:observedflux}) before the spectrum-specific calibration. The scale $a_s$ and colour tilt $b_s$ allow for uncertainty in spectral calibration, while $j_s$ is the logarithm of the additional fractional scatter. The fixed pivot wavelength $\lambda_{{\rm piv},s}$ sets the reference for the tilt. Appendix~\ref{app:joint-diagnostics} gives the wavelength sampling, masks and adopted errors. We treat the retained spectral samples as independent.

\begin{figure*}
\centering
\includegraphics[width=\textwidth]{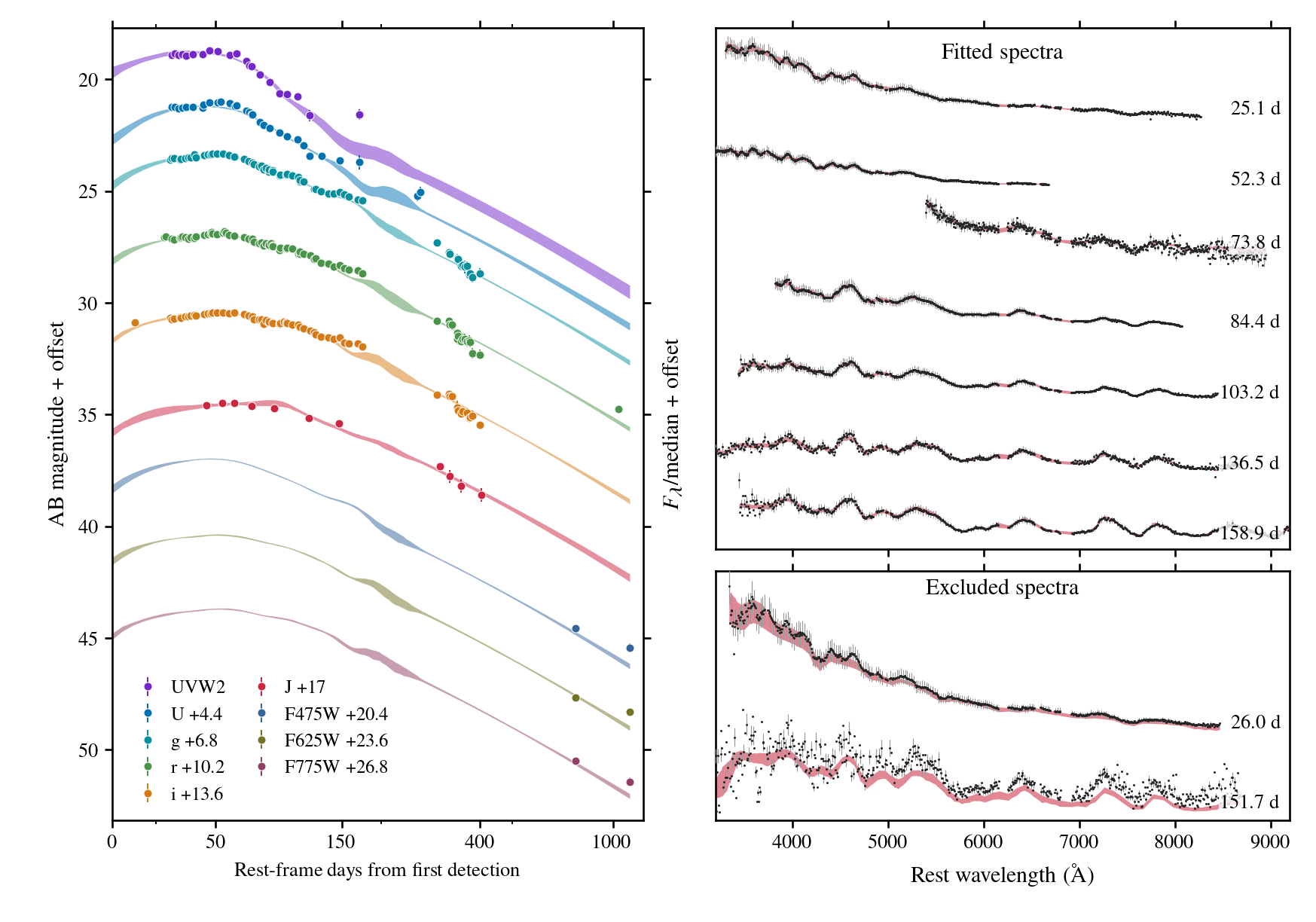}
\caption{Joint photometric and spectroscopic inference for SN~2015bn. Left: ultraviolet, optical and near-infrared photometry and joint-model predictions (nine bands are shown, including all six HST measurements in F475W, F625W and F775W; all 21 bands enter the fit), with additive magnitude offsets indicated in the legend. The late Magellan measurement is shown in $r$. Upper right: seven fitted spectra and their reconstructions. Lower right: the excluded spectra at 26 and 152 days and their predictions without recalibration. Spectral phases are rest-frame days from the first retained photometric detection. Each spectrum and its prediction are divided by the observed median flux and offset vertically. Points show observations; shading encloses approximate central 90$\%$ credible intervals, including uncertainty in calibration only for the fitted spectra.}\label{fig:2015bn-training}
\end{figure*}

\subsection{Physical models}\label{sec:physical-models}
We compare magnetar-plus-nickel heating, radioactive heating alone and circumstellar interaction plus nickel. Each predicts a bolometric luminosity and expansion history, which we combine with the spectral prescription above.

We use the same constant optical and gamma-ray opacities, $0.1$ and $0.01\,{\rm cm^2\,g^{-1}}$, respectively, for the catalogue models. These fixed effective coefficients are motivated by optical opacities used for stripped-envelope supernovae~\citep{Inserra2013} and estimates of the opacity to magnetar radiation~\citep{Nicholl2018HST}.

\subsubsection{Magnetar heating}
We use the magnetar-driven supernova model of \citet{Omand2024}, which builds on dynamical models of magnetar-heated merger ejecta~\citep{Yu2013,sarin2022}. It includes diffusion, deposition and expansion, with parameters
\begin{equation}
\theta=(t_0,\Mej,\log_{10}\Esn,\log_{10}L_0,\tau_{\rm sd},n,f_{\rm Ni}).
\end{equation}
Here $t_0$ is the observer-frame explosion date, $\Mej$ the ejecta mass, $\Esn$ the initial explosion-energy scale, $L_0$ the initial magnetar luminosity, $\tau_{\rm sd}$ the spin-down time, $n$ the braking index and $f_{\rm Ni}=\Mni/\Mej$ the initial nickel mass fraction. The input magnetar luminosity follows
\begin{align}\label{eq:engineinput}
L_{\rm in}(t_{\rm s})&=L_0\left(1+\frac{t_{\rm s}}{\tau_{\rm sd}}\right)^{-(n+1)/(n-1)},\\
E_{\rm in}&=\int_0^\infty L_{\rm in}(t_{\rm s})\,\mathrm{d}t_{\rm s}
=\frac{n-1}{2}L_0\tau_{\rm sd},\nonumber
\end{align}
where $t_{\rm s}$ is time since explosion in seconds. $E_{\rm in}$ is the total energy supplied by the engine before leakage or conversion into radiation and ejecta motion. If spin-down provides the engine power, this energy comes from the magnetar's rotation. We do not impose a neutron-star rotational-energy ceiling on combinations of $L_0$, $\tau_{\rm sd}$ and $n$, so not every inferred engine corresponds to a physically allowed birth spin.

The magnetar can change both the luminosity and the expansion of the ejecta. We infer its braking index $n$ instead of fixing it to the dipole value $n=3$, and evolve the ejecta expansion and internal energy together. Deposited engine energy can then accelerate the ejecta, changing diffusion and thermalisation as well as supplying radiation.
The parameter $\Esn$ sets the initial velocity through $v_0^2=2\Esn/\Mej$ and the initial comoving internal-energy scale. Subsequent engine heating changes the expansion, so $\Esn$ is not the final ejecta kinetic energy. The evolving kinetic energy is $E_{\rm kin,ej}(t)=[\Gamma(t)-1]\Mej c^2$, with $\Gamma=(1-v^2/c^2)^{-1/2}$ calculated from the ejecta velocity $v$. The model includes relativistic corrections as these become important in certain parts of the parameter space for magnetar-driven supernovae, although it is less relevant for SLSN.

Both magnetar fits include radioactive heating with the same free nickel fraction. The dynamical model assumes full trapping of the Ni/Co heating; its gamma-ray deposition factor applies to the magnetar input. We keep these physical assumptions fixed between the two magnetar SED prescriptions, with the shared priors given in Appendix~\ref{app:priors}.

\subsubsection{Radioactive heating}
Our radioactive reference uses the one-zone diffusion model of \citet{Arnett1982} implemented in \texttt{snmix}~\citep{Sarin2026_mixing}, with heating from the decay of $^{56}$Ni and $^{56}$Co. We sample $t_0$, $\Mej$, $\Esn$ and $f_{\rm Ni}$ under the same priors as the magnetar fits, but omit $L_0$, $\tau_{\rm sd}$ and $n$. We assume homologous expansion with a fixed characteristic velocity \(v_{\rm sc}=(2E_{\rm SN}/M_{\rm ej})^{1/2}\), and the model includes gamma-ray leakage from radioactive heating. We use the flexible SED for this comparison. Thus the magnetar and radioactive models differ in their expansion and trapping prescriptions as well as their power sources.

\subsubsection{Circumstellar interaction}\label{sec:csm-model}
Interaction provides an alternative source of luminosity by converting ejecta kinetic energy into radiation. We combine the framework of \citet{SarinHirai2026} with the same temperature-anchored flexible SED used for magnetar heating. We adopt static circumstellar material, the thin-shell shock solution and a constant efficiency $\epsilon$ for converting shock power into radiation. We describe the freely expanding ejecta with a broken power-law density profile~\citep{Matzner1999}. We fix the inner and outer slopes to $\delta=1$ and $n=10$, as in the interaction benchmarks of \citet{SarinHirai2026}. We allow the ejecta mass, initial energy and CSM structure to vary between events. To allow more general environments than a single power law, we describe the CSM density with eight nodes equally spaced in logarithmic radius between the inner and outer shell radii, $r_{\rm in}$ and $r_{\rm out}$, using shape-preserving interpolation in $\log_{10}\rho$--$\log_{10}r$. A prior on second differences favours small changes in slope between adjacent intervals. The thermal reference uses the CSM photospheric radius. We also include radioactive heating with $M_{\rm Ni}=f_{\rm Ni}M_{\rm ej}$ and diffusion through the ejecta and CSM.

To compare interaction with magnetar heating, we keep the mass, initial-energy, nickel-fraction, dust and spectral priors the same. We replace the three magnetar engine parameters with the CSM density profile, radial bounds and conversion efficiency. Appendix~\ref{app:priors} gives the density-profile and shell priors. The comparisons therefore include differences in dynamics as well as heating.

\subsection{Posterior inference}\label{sec:inference}
For an event $i$ and model $\mathcal M$, we infer
\begin{equation}\label{eq:posterior}
p(\theta_i,\phi_i,A_{V,i},\psi_i\mid d_i,\mathcal M)
=\frac{\mathcal L_i\,\pi(\theta_i,\phi_i,A_{V,i},\psi_i\mid\mathcal M)}{Z_i(\mathcal M)},
\end{equation}
where $d_i$ denotes the observations, $\theta_i$ contains the physical parameters, $\phi_i$ the SED parameters, $\psi_i$ the spectral calibration and scatter parameters when spectra are included, $\pi$ is the joint prior, and $Z_i$ is the evidence. We multiply the photometric and spectral likelihoods, $\mathcal L_i=\mathcal L_{{\rm phot},i}\mathcal L_{{\rm spec},i}$, assuming the measurements are independent conditional on these parameters. We fit each event independently under the same prior family. We use the Bayesian evidences for model comparison which builds in an Occam penalty. 

We use GPU nested sampling~\citep{Skilling2006}, adapting the infrastructure of \citet{Yallup2026} in BlackJAX~\citep{Cabezas2024}, to infer the catalogue posteriors and evidences. We sample physical and spectral parameters jointly, using 512 live points and a remaining-evidence tolerance of $0.1$. The individual joint-spectroscopy fits use Markov chain Monte Carlo (MCMC). Appendix~\ref{app:stronger} gives the catalogue sampling checks, and Appendix~\ref{app:joint-diagnostics} gives the joint-fit diagnostics.

All four catalogue models use the same log-uniform prior on the initial nickel fraction, $10^{-4}\le f_{\rm Ni}\le0.6$. This avoids imposing a different nickel-mass restriction on each power source. The physical, extinction and spectral priors are given in Appendix~\ref{app:priors}.

We test posterior coverage with simulated observations in Appendix~\ref{app:calibration}.

\section{SN 2015bn: joint photometry and spectroscopy}\label{sec:2015bn}
We first demonstrate the framework with SN~2015bn, whose extensive photometry and spectral sequence allow us to follow both the luminosity evolution and the changing emission and absorption features. We jointly fit 565 photometric measurements from \citet{Gomez2024} and seven spectra retrieved through WISeREP~\citep{Yaron2012}. Five of the fitted spectra are associated with \citet{Nicholl2016} in the archive and two come from the PESSTO data release~\citep{Smartt2015}. The photometry includes all six HST measurements in F475W, F625W and F775W across both late epochs of \citet{Nicholl2018HST}, while the fitted spectra span approximately $-26$ to $+108$ rest-frame days from peak.

We combine the dynamical magnetar-plus-nickel model with the temperature-anchored SED, adding correlated spectral features on scales of 20 days and 80\,\AA. The resulting model has 1318 sampled parameters, with the luminosity, host extinction and evolving spectrum shared by the photometric and spectroscopic predictions. Figure~\ref{fig:2015bn-training} shows that this joint fit captures the multiband evolution and broad spectral structure.

We then predict the spectra at MJD~57071 and 57211, which were excluded from the fit, without adjusting their scale or tilt. These correspond to 26 and 152 rest-frame days from first detection (Fig.~\ref{fig:2015bn-training}). The early prediction follows the observed shape closely; the later prediction retains a flux mismatch. We inspected these observations during model development, so this is not a blind validation. Appendix~\ref{app:joint-diagnostics} gives the sampling diagnostics underlying the approximate 90$\%$ intervals.

A natural next step is to test whether joint fits can recover when individual features appear or fade between spectra. If the changes are visible in the light curves, we could use them to follow changes in ionisation even when spectra are sparse.

\section{The SLSN sample}\label{sec:sample}
We use the photometric compilation of \citet{Gomez2024}, selecting objects with a measured redshift, observations before and after peak, at least three bands and at least 35 archived measurements. These cuts leave 212 of the 262 objects. We then require the gold classification, which identifies spectra consistent with SLSNe and multiband coverage before and after peak. Of the 168 gold objects, 154 pass our sampling cuts. Appendix~\ref{app:individual} gives the original selection experiment and exclusions. The cuts depend on classification and coverage, rather than the inferred physics or fit quality. We stress that many of the objects in our sample have extensive observations not included in our analysis~\citeg{Schulze2024}. These additional observations, particularly at late times, can substantially change the physical interpretation~\citep{Moriya2017,Moriya2026ibb}.

All photometry comes from this compilation, including the SN~2015bn and SN~2017gci demonstrations. We fit the selected observations over their full time span after applying the cuts in Section~\ref{sec:framework}; the 35-measurement cut applies before that filtering. Each object is fitted with four combinations: magnetar-plus-nickel heating with cutoff and flexible SEDs, and radioactive and CSM-plus-nickel heating with flexible SEDs.

The model preferences are largely insensitive to this additional selection. In the original 212 objects, 198 favour the flexible SED, while 120 favour CSM, 91 magnetar and one radioactive heating. The flexible-SED and CSM fractions are approximately 93 and 57$\%$ in either sample. The paper and online catalogue report the 154 gold objects, with all four fits in the machine-readable tables and preferred-model summaries in Appendix~\ref{app:full-catalogue}.

\subsection{SN 2020znr: the spectral prescription and physical inference}
\begin{figure*}
\centering
\includegraphics[width=\textwidth]{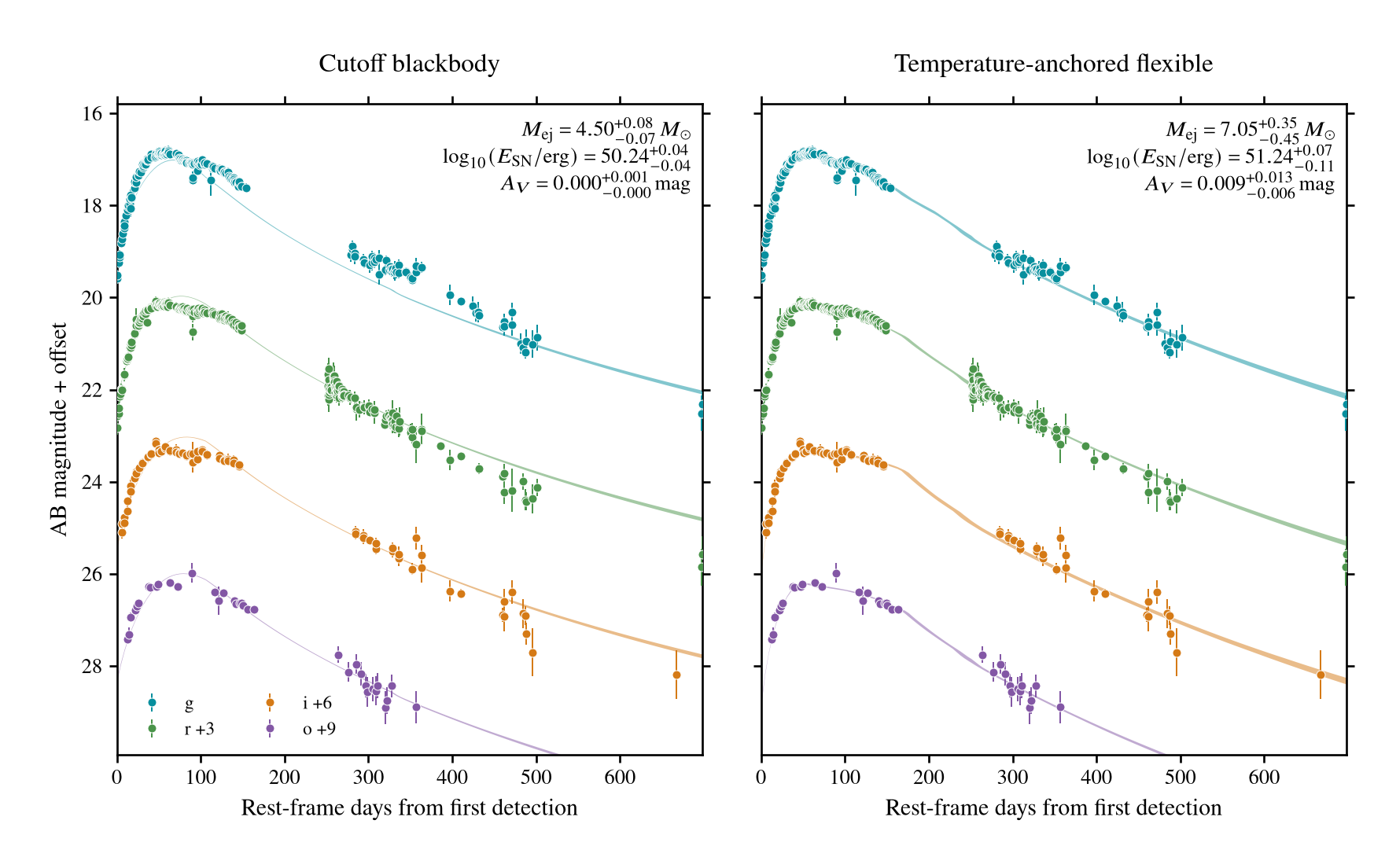}
\caption{The same SN~2020znr photometry fitted with magnetar-plus-nickel heating and a cutoff blackbody (left) or temperature-anchored flexible SED (right). Filter colours, magnitude offsets and axes are identical. Points show observations and shading shows central 90$\%$ model intervals, excluding measurement noise. Predictions outside the observations are extrapolations. Annotations give posterior medians and central 68$\%$ intervals for ejecta mass, $\log_{10}(E_{\rm SN}/{\rm erg})$ and host $A_V$ in magnitudes. The physical model and physical priors are shared; changing the spectral prescription changes both the fit and the inferred explosion properties.}\label{fig:2020znr-mapping}
\end{figure*}

SN~2020znr shows how the spectral prescription changes the inferred explosion (Fig.~\ref{fig:2020znr-mapping}). For the same 671 photometric measurements, allowing spectral freedom reduces the posterior-median $\chi^2/N$ from 6.63 to 0.72 and moves the ejecta mass from $4.50^{+0.08}_{-0.07}$ to $7.05^{+0.35}_{-0.45}\,\Msun$. Here $\chi^2/N$ is the mean squared residual in units of the adopted variance, without subtracting fitted degrees of freedom. Both fits favour small host extinction and neither mass posterior reaches its prior boundary. 

\subsection{Physical consequences of the spectral prescription}
\begin{figure*}
\centering
\includegraphics[width=\textwidth]{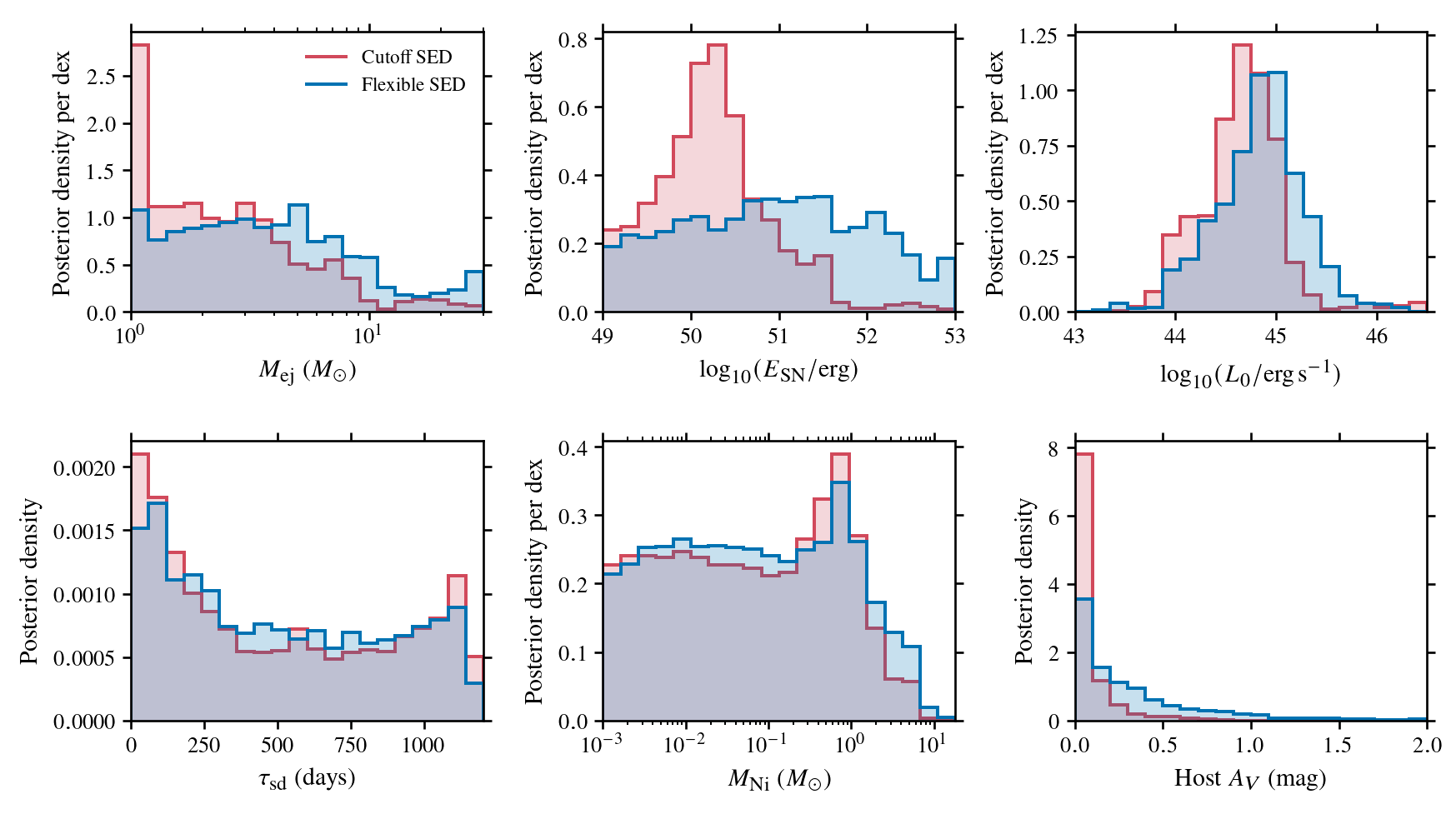}
\caption{Inferred magnetar-plus-nickel parameters under cutoff (rose) and flexible (blue) SEDs for the same 154 objects. Histograms combine stratified posterior draws with equal weight per event and common bins. Mass, energy and luminosity axes are logarithmic; spin-down time is in days. Nickel masses are calculated from each joint draw as $M_{\rm Ni}=f_{\rm Ni}M_{\rm ej}$. The shared physical priors and observations isolate the effect of the spectral prescription.}\label{fig:physical-response}
\end{figure*}

The improvement seen in SN~2020znr extends across the sample. We find that 144 of 154 objects favour spectral freedom, including 111 with a natural-log Bayes factor $\ln\mathcal B>5$. With the dynamics, physical priors and observations held fixed, we can examine how this changes the inferred explosions (Fig.~\ref{fig:physical-response}). We combine event posteriors with equal weight throughout the population figures, so the distributions include both individual uncertainty and diversity across the fitted sample, without a selection correction.

Allowing spectral freedom generally gives more massive ejecta, with an increase in 133 objects and a typical increase of $32\%$. Individual mass ratios range from 0.38 for SN~2007bi to 6.87 for DES16C2aix, while the median mass across the sample moves from $2.10$ to $3.30\,\Msun$. The larger masses also come with broader uncertainties. The central $68\%$ interval width divided by the median mass increases by a typical factor of $2.40$. The choice of SED changes both the inferred mass and how precisely we appear to know it.

This change in mass is accompanied by higher initial explosion energies, with a median increase of $0.59$ dex in $\log_{10}\Esn$ between the flexible and cutoff fits. The engine parameters shift less (Fig.~\ref{fig:physical-response}). The median change in $\log_{10}L_0$ is $+0.16$ dex, and the median change in $\log_{10}\tau_{\rm sd}$ is $-0.03$ dex, comparing the posterior medians for each object. The spin-down times, braking indices and nickel fractions still span broad ranges.

\section{Power-source inference with a flexible SED}\label{sec:engines}
The changes in inferred mass and energy raise a related question: does spectral freedom also change which power sources can explain the observations? We first compare magnetar-plus-nickel heating with radioactive heating alone, allowing both the same spectral freedom.

For event $i$, the Bayes factor is
\begin{equation}\label{eq:evidence}
\mathcal B_{{\rm MN},{\rm A},i}=\frac{Z_i({\rm MN\mbox{-}flex})}{Z_i({\rm A\mbox{-}flex})},
\end{equation}
where MN-flex and A-flex denote the temperature-anchored magnetar-plus-nickel and Arnett models. The sign of $\ln\mathcal B_{{\rm MN},{\rm A},i}$ indicates which model is favoured, with positive values favouring magnetar-plus-nickel. Both marginalise over spectral freedom and extinction. Magnetar-plus-nickel has higher evidence in 152 of 154 objects, including 143 with $\ln\mathcal B_{{\rm MN},{\rm A}}>5$; the median $\ln\mathcal B$ is $140.1$.

The radioactive fits also require large nickel masses to supply the luminosity. Their posterior-median nickel masses exceed $3\,\Msun$ in all 154 objects and $7\,\Msun$ in 137. In the flexible magnetar-plus-nickel fits, only five objects exceed $3\,\Msun$ and none exceeds $7\,\Msun$. The common priors allow $\Mni\le18\,\Msun$, and several Arnett solutions approach this limit. The radioactive interpretation therefore has to explain both the large required yields and the poorer light-curve fits.

Only two objects favour radioactive heating over the magnetar model: PTF10hgi (SN~2010md) and SN~2019kws, with magnetar--Arnett $\ln\mathcal B$ values of $-16.02$ and $-0.99$, respectively. Only PTF10hgi exceeds a five-unit preference for the radioactive model, which requires a nickel-mass median of $5.50\,\Msun$. Both objects nevertheless favour CSM when all three models are compared. For PTF10hgi, the late radio source is consistent with a magnetar wind nebula or an off-axis jet~\citep{Eftekhari2019,Law2019}. The radio source provides an independent test of a central engine. Broadband emission from magnetar-powered gamma-ray bursts illustrates how components can be distinguished beyond the optical light curve~\citep{Omand2025}.

\subsection{Interaction versus central-engine heating}\label{sec:csm-results}
\begin{figure*}
\centering
\includegraphics[width=\textwidth]{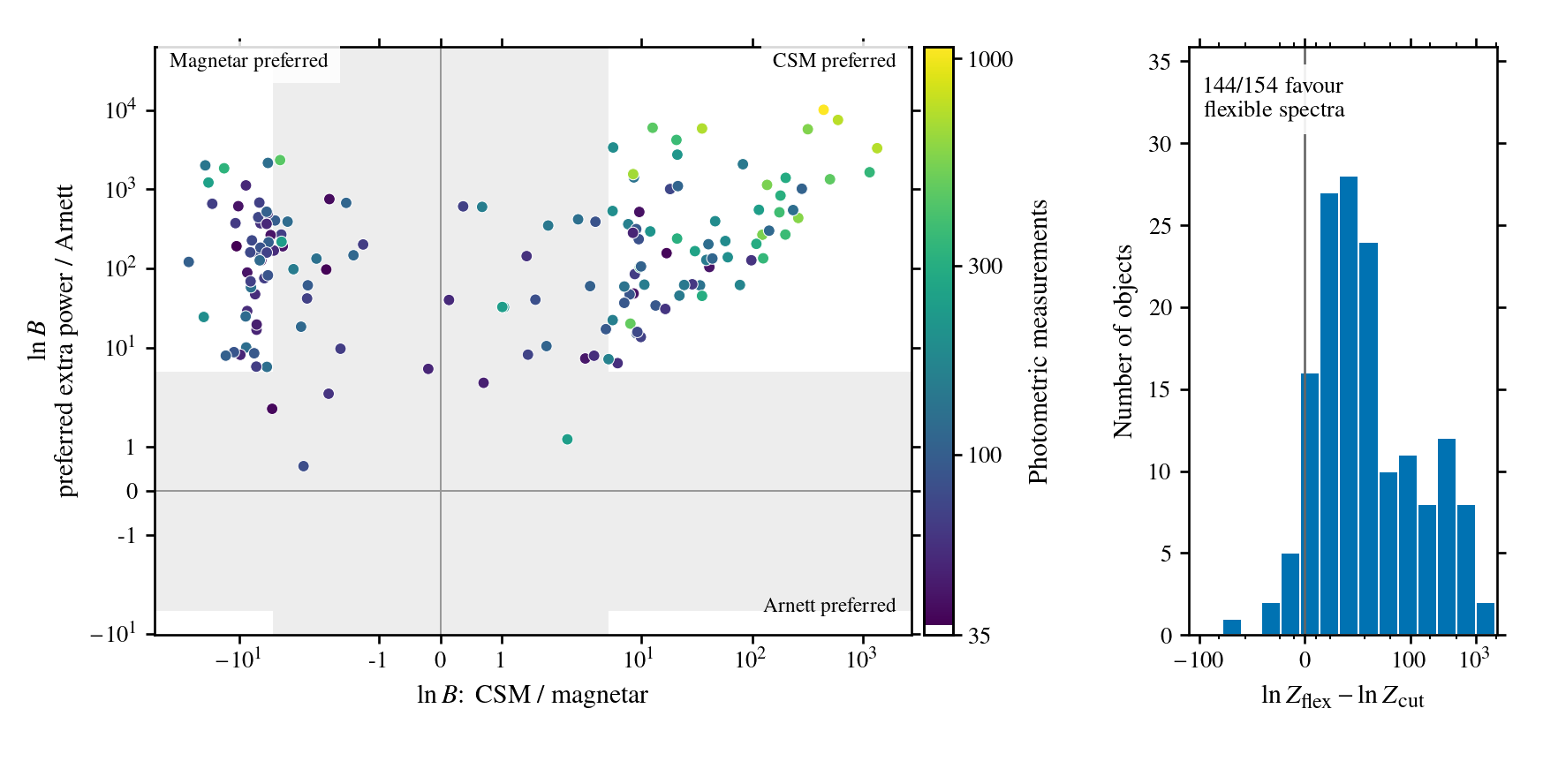}
\caption{Power-source and spectral-model preferences. Left: $\ln\mathcal B$ values for all 154 objects. The horizontal axis compares CSM with magnetar heating; the vertical axis compares the better of these with radioactivity. The upper right favours CSM, the upper left magnetars, and the lower half radioactivity. Grey strips mark contrasts within five; colours show the number of measurements. Symmetric-logarithmic axes display both small and large contrasts. Right: counts by flexible-minus-cutoff magnetar log evidence, on an inverse-hyperbolic-sine scale, $5\,\mathrm{asinh}(\Delta\ln Z/5)$.}\label{fig:csm-evidence}
\end{figure*}

Although radioactivity alone is disfavoured for most events, the additional luminosity need not come from a magnetar. Including interaction gives 88 CSM-preferred and 66 magnetar-preferred objects, with none preferring radioactivity (Fig.~\ref{fig:csm-evidence}). The median CSM--magnetar $\ln\mathcal B$ is 1.96. Seventy objects favour CSM by more than five, while 45 favour the magnetar by more than five, of which 44 also exceed Arnett by this threshold. CSM also has higher evidence than Arnett in 148 of 154 objects, with a median $\ln\mathcal B$ of 152.1.

Within this mixed sample, interaction is more strongly favoured among densely observed events, and objects with more than 250 measurements have a median CSM--magnetar $\ln\mathcal B$ of 124.9. This may reflect the ability of structured interaction to reproduce more complex luminosity evolution, although repeated systematic discrepancies also become more apparent with dense observations.

The inferred nickel masses also depend on the assumed power source. The five flexible magnetar fits with median nickel masses above $3\,\Msun$ are SN~2010hy, SN~2020auv, SN~2020qlb, SN~2020vpg and SN~2020znr. Four prefer interaction overall; only SN~2020vpg prefers magnetar heating. Several of these large nickel masses are tightly constrained within the model, suggesting that the treatment of heating or trapping may be inadequate.

Among the 88 CSM-preferred objects, 32 have posterior-median nickel masses above $1\,\Msun$ and 22 above $3\,\Msun$. Thus interaction-plus-nickel fits also require challenging radioactive yields in a substantial subset of events. This may reflect limitations in the interaction model or in how it combines shock heating with radioactive decay.

\begin{figure*}
\centering
\includegraphics[width=\textwidth]{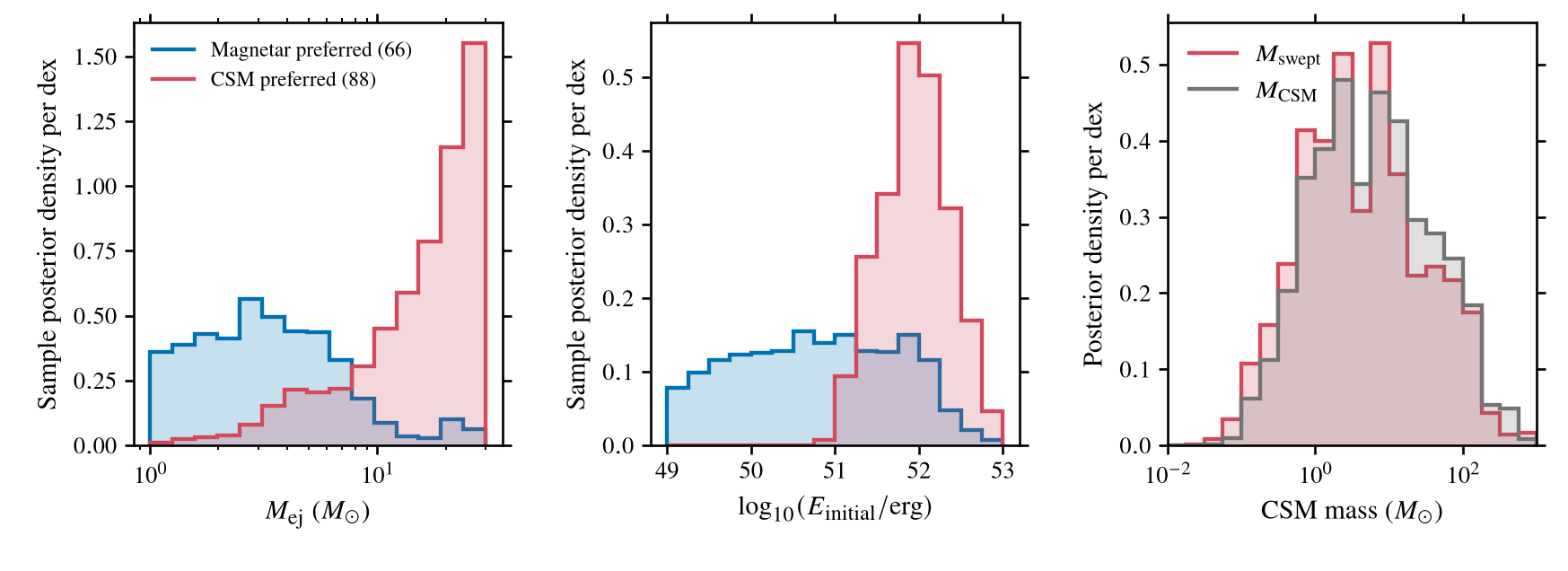}
\caption{Physical properties inferred from each object's highest-evidence flexible model. Left and centre: ejecta mass and initial energy, with model components weighted by their fractions of the 154 objects. Right: mass swept up by the final observation ($M_{\rm swept}$) and total profile mass ($M_{\rm CSM}$), normalised within the 88 CSM-preferred objects. Distributions use full posterior weights and equal weight per event; density is per dex. The census includes 40 ambiguous model assignments.}\label{fig:physical-distributions}
\end{figure*}

\begin{figure*}
\centering
\includegraphics[width=\textwidth]{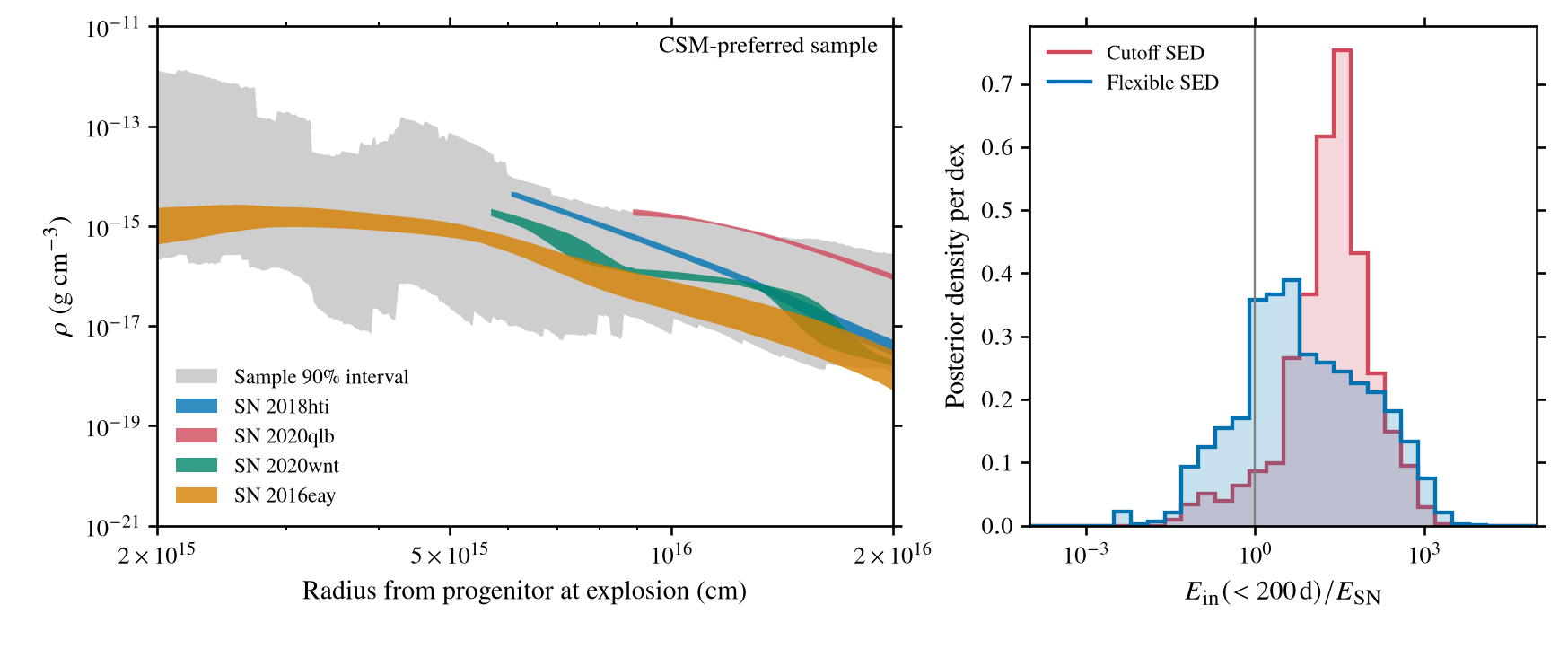}
\caption{Circumstellar environments and engine energy. Left: initial, unshocked CSM density at explosion. The grey band encloses the combined 5th--95th percentiles, weighting events equally. At each radius we include CSM-preferred objects whose shell contains that radius and whose shock reaches it in at least 90$\%$ of draws. The contributing sample varies with radius. Coloured 90$\%$ intervals highlight three densely observed objects and SN~2016eay. Right: engine energy supplied within 200 rest-frame days divided by initial explosion energy for all 154 magnetar fits. Histograms retain posterior correlations and weight events equally; the line marks equal energies.}\label{fig:csm-profiles}
\end{figure*}

Reweighting the flexible magnetar posteriors to a log-uniform spin-down time over the same range leaves the total census at 88 CSM and 66 magnetar preferences, with four individual assignments changing. Strong preferences over both alternatives change from 70 to 71 for CSM and from 44 to 40 for magnetars. The number of magnetar fits with median supplied energy above $3\times10^{52}$ erg falls from 72 to 56. Appendix~\ref{app:stronger} gives the reweighting and its sampling limitations.

\subsection{Ejecta and circumstellar masses}\label{sec:census}
To examine what these competing interpretations imply for the progenitors, we compare the physical parameters from each object's highest-evidence flexible model (Fig.~\ref{fig:physical-distributions}). This includes 70 strongly CSM-preferred and 44 strongly magnetar-preferred objects, along with 40 ambiguous assignments.

The combined posteriors give median ejecta masses of $18.2\,\Msun$ for CSM-preferred objects and $3.1\,\Msun$ for magnetar-preferred objects, with initial-energy medians $\log_{10}(E_{\rm initial}/{\rm erg})=51.96$ and $50.80$, respectively. The larger masses and energies inferred for interaction may reflect the need to draw on the initial kinetic energy of the ejecta, while a magnetar can supply energy throughout the evolution. Whether the two groups also differ in progenitor mass remains an open question.

The interaction interpretation also requires material around the progenitor. We distinguish the CSM swept up by the final observation from the total mass in the inferred profile, since the outer material is less directly constrained, although it can affect diffusion and the photosphere. The CSM-preferred fits imply a median swept-up mass of $4.2\,\Msun$ and total profile mass of $6.1\,\Msun$, with central 90$\%$ ranges of $0.22$--$121\,\Msun$ and $0.33$--$158\,\Msun$. These reservoirs suggest substantial pre-explosion mass loss. We stress that these are spherical-equivalent masses, $4\pi\int\rho(r)r^2\,\mathrm dr$, i.e., the same density confined to a disc covering a tenth of the total solid angle contains a tenth of the mass. Quantifying this effect requires modelling how the geometry changes shock heating and radiative transfer~\citep{SarinHirai2026}. We discuss the extreme solutions below.

\begin{figure*}
\centering
\includegraphics[width=\textwidth]{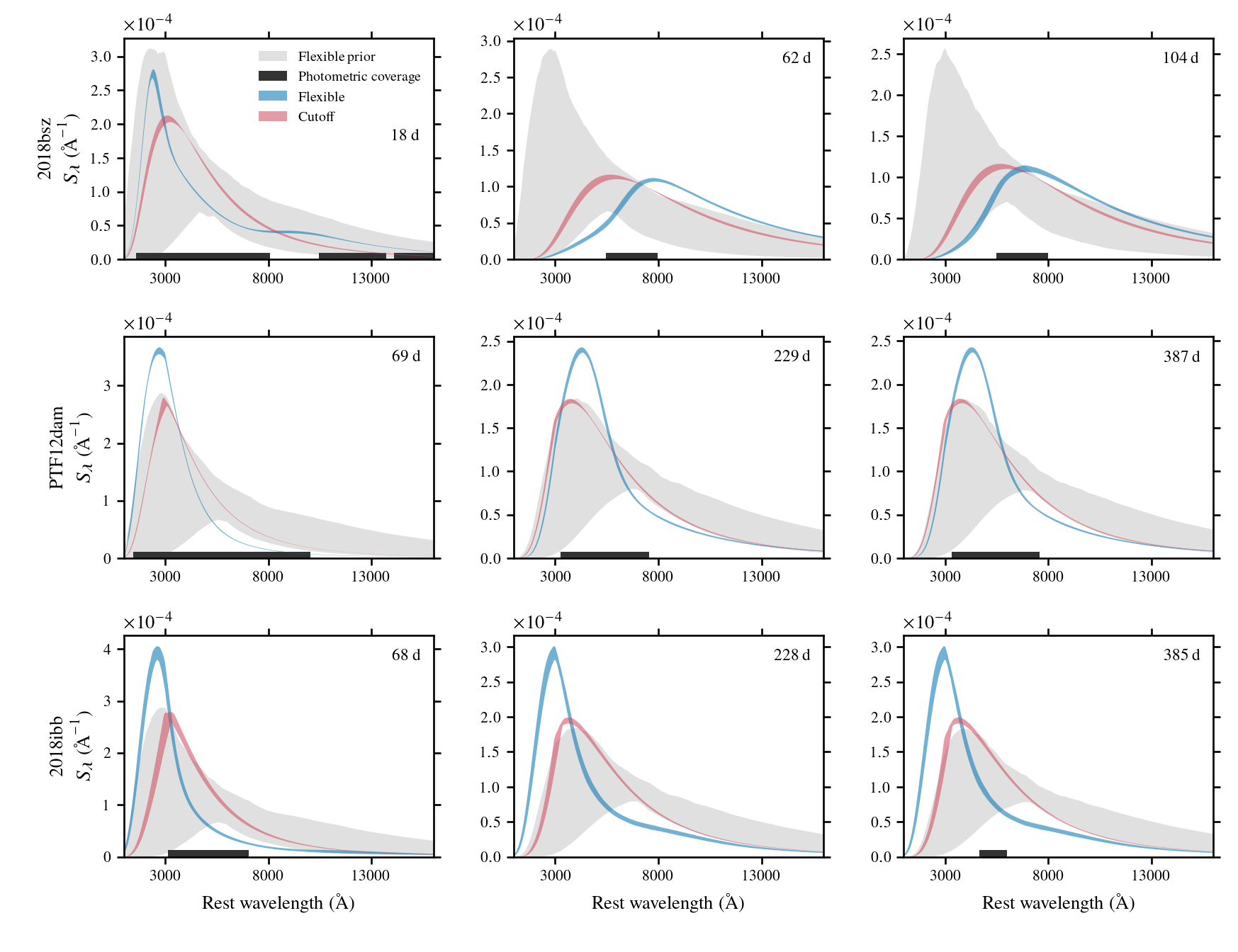}
\caption{Spectral reconstructions for SN~2018bsz, PTF12dam and SN~2018ibb at 15, 50 and 85$\%$ of their observed time spans. Labels give rest-frame days from first detection. Blue and rose bands show central 90$\%$ intervals of intrinsic $S_\lambda$ under flexible and cutoff prescriptions. Grey shows the 5th to 95th percentiles of the flexible-SED prior at each wavelength. Fits can lie outside this band if the data favour spectra drawn from the prior tails. Black strips mark filters observed within five rest-frame days of each epoch. These provide broadband constraints; emission outside their coverage depends on spectral extrapolation.}\label{fig:supported-sed}
\end{figure*}

\subsection{Circumstellar environments and engine energy}
The density profiles show how this circumstellar material is distributed, revealing departures from a steady wind or a single power-law shell. Figure~\ref{fig:csm-profiles} shows the initial density at explosion over the radii reached during the observations, including curvature at smaller radii in SN~2016eay.
For an assumed outflow speed $v_w$, these profiles would imply $\dot M(r)=4\pi r^2\rho(r)v_w$ at look-back time $r/v_w$. However, converting the structure into a history of winds or eruptions requires the velocity and geometry as well as the density, and is sensitive to the assumed velocity profile~\citep{SarinHirai2026}.

For some objects the swept-up mass alone is difficult to reconcile with plausible progenitors. The swept-up mass medians reach $166\,\Msun$ for SN~2020znr and $599\,\Msun$ for SN~2021hpc (Table~\ref{tab:model-specific-catalogue}). If the interaction is confined to part of the ejecta, the same local density can correspond to less mass. How much less depends on how efficiently the shocks radiate and how their emission escapes~\citep{SarinHirai2026}. Simulations of pre-explosion mass loss could test whether proposed progenitors can produce the required densities and geometries.

For magnetar heating, the corresponding question is how much energy comes from the original explosion and how much the engine supplies afterwards. The median ratio $E_{\rm in}(<200\,{\rm d})/E_{\rm SN}$ falls from $25.9$ with cutoff spectra to $5.8$ with flexible spectra (Fig.~\ref{fig:csm-profiles}). Here the numerator is the supplied engine energy before deposition losses, calculated by integrating equation~(\ref{eq:engineinput}) for each joint posterior draw. With a flexible SED, the initial explosion accounts for a larger share of the inferred energy budget.

In a dynamical magnetar model, early expansion and later acceleration both affect the temperature, diffusion and luminosity. A restrictive photospheric prescription can therefore make the initial energy appear well determined by forcing those quantities to reproduce the observed colours in a particular way.

When we relax that prescription, the initial energy also becomes less precisely determined: its median 68$\%$ interval width grows from 0.50 to 0.84 dex in $\log_{10}E_{\rm SN}$. Five flexible fits have medians above $10^{52.8}$ erg, near the $10^{53}$ erg prior bound. The broader distribution reflects uncertainty in separating initial energy from subsequent heating. The number of objects with a median initial energy above $2\times10^{51}$ erg increases from 10 to 53. This comparison uses a reference energy, since the energy available from neutrino heating depends on the progenitor. If the higher energies are confirmed by spectra, velocity measurements or radiation-hydrodynamical models of the expansion, they would motivate testing whether neutrino heating alone can supply the inferred energy or whether magnetic stresses contribute to the explosion.

\begin{figure*}
\centering
\includegraphics[width=\textwidth]{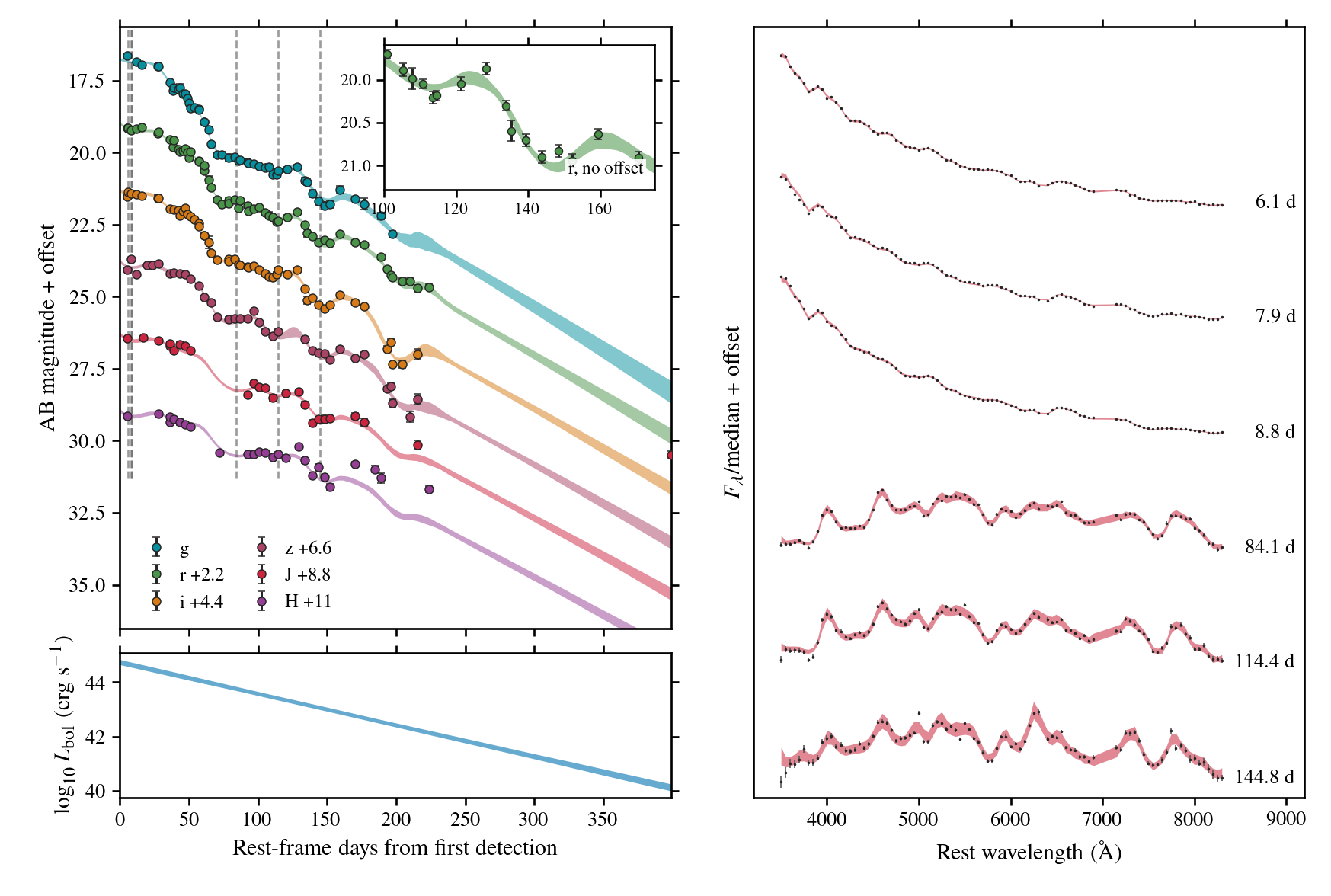}
\caption{SN~2017gci: a joint fit reproduces the optical rebrightenings and spectral evolution while the bolometric luminosity declines smoothly. Upper left: six selected optical and near-infrared light curves and their joint-model predictions over the full time range, with additive offsets; the inset enlarges the $r$-band wiggles without an offset. Vertical dashed lines mark the six fitted spectral epochs. Lower left: the bolometric luminosity inferred under the smooth model. Right: six fitted optical spectra, divided by their observed medians and offset vertically, with phases in rest-frame days from first detection. Points show observations. Shading shows the central 90 per cent of the model predictions, including spectral calibration uncertainty and excluding measurement noise.}\label{fig:spectral-bumps}
\end{figure*}

\subsection{Spectral coverage and prior sensitivity}\label{sec:uv-sensitivity}
Figure~\ref{fig:supported-sed} shows which parts of the inferred spectrum are supported by observations for SN~2018bsz, PTF12dam and SN~2018ibb.

The poorly observed UV matters because it contributes to the bolometric luminosity that the physical model must supply. A hot thermal reference can place appreciable luminosity there while still matching the optical data. We identify 31 fits across 27 gold-sample objects with high effective temperature floors and no contemporaneous UV observations. For these objects, part of the inferred energy budget depends on the temperature prior.

To test this dependence, we refit five cases with the effective temperature floor restricted to 1000--7000 K. The cooler fits assign less luminosity to the UV and infer lower ejecta masses in all four magnetar fits. All five alternatives fit the observations less well and have lower evidence ($\Delta\ln Z=-17$ to $-72$). Late UV observations could test the bolometric corrections implied by the optical colours. We note that imposing a low UV fraction on every event would also be too restrictive, since the late colours of SN~2019szu permit a fraction of about 0.44 in 1000--3000\,\AA\ under the thermal extrapolation. We show the individual tests in Appendix~\ref{app:uv-sensitivity}.

\section{Photometric bumps from spectral evolution}\label{sec:bumps}
Light-curve undulations have been interpreted as variability in the central engine, including magnetar precession, or as circumstellar interaction~\citep{Hosseinzadeh2022Bumps,Chen2023,Farah2026Precession}. For SN~2017gci, \citet{Fiore2021} identified two late rebrightenings and a possible H$\alpha$ feature, motivating an interpretation involving interaction with hydrogen-rich material. We examine a complementary question: whether a feature in an individual band requires a corresponding feature in bolometric luminosity.

For a fixed distance, redshift and extinction law, we can write a model band flux as $F_b(t)=L_{\rm bol}(t)K_b(t)$, where $K_b$ is the flux per unit bolometric luminosity. It is obtained by attenuating and redshifting the normalised SED, integrating it through the filter response and applying the distance and band normalisation. Hence,
\begin{equation}
\frac{d\ln F_b}{dt}=\frac{d\ln L_{\rm bol}}{dt}+\frac{d\ln K_b}{dt}.
\end{equation}
A band can therefore brighten during bolometric decline if its share of the luminosity grows sufficiently quickly. We test whether this can reproduce the observed bumps while also matching the spectra, which constrain how that redistribution occurs.

For this test we do not need to choose between magnetar and interaction heating. We use SN~2017gci~\citep{Fiore2021} and jointly fit 341 photometric measurements and six optical spectra with a smooth, single-peaked empirical bolometric curve,
\begin{equation}
L(t)=A\frac{\exp[-u/(t_r+t_d)]}{1+\exp(-u/t_r)},\qquad t_r,t_d>0,
\end{equation}
where $u$ is a shifted rest-frame time, $t_r$ and $t_d$ set the rise and decline timescales, and $A$ sets the luminosity scale. This function has one maximum and no secondary bolometric bumps. To resolve the observed spectral features and their evolution, we allow departures from a smoothly cooling thermal spectrum on characteristic scales of 10 days and 80~\AA. We describe these departures with 1280 correlated coefficients. This gives the joint fit finer spectral and temporal resolution than the catalogue fits; Appendix~\ref{app:priors} specifies the deformation and its amplitude bound. We fit all six spectra, marginalising over their scale and tilt uncertainties. Appendix~\ref{app:joint-diagnostics} gives the sampling diagnostics.

The joint fit reproduces two optical rebrightenings and the spectral sequence while the bolometric luminosity declines (Fig.~\ref{fig:spectral-bumps}). The inferred $r$-band brightening is 0.14 mag (central 90$\%$ interval 0.01--0.21) between 112.7 and 123.9 rest-frame days from first detection, and 0.32 mag (0.21--0.42) between 147.1 and 161.4 days. Over those intervals the bolometric luminosity dims by approximately 0.33 and 0.42 mag. The optimised solution has photometric $\chi^2/N=2.83$, and median absolute fractional residuals of the calibrated spectral predictive medians range from 0.7 to 4.2$\%$. The model misses an isolated $J$-band detection at MJD~58411.32, about 400 rest-frame days from first detection, retained from the template-subtracted data of \citet{Fiore2021}, and under-predicts four late $H$-band measurements. Dust emission~\citep[e.g.][]{Omand2019Dust} or residual host-subtraction errors could contribute to the infrared discrepancy.

In this solution, the optical bands brighten by receiving a larger share of a declining luminosity. The redistribution involves both the resolved spectral features and changes in the total optical fraction, with luminosity moving between observed and unobserved wavelengths. The spectra constrain the optical structure, while UV observations during the bumps would determine how much of this redistribution occurs outside the optical. The inferred UV fraction depends strongly on host extinction; Appendix~\ref{app:joint-diagnostics} gives this sensitivity test.

In the photometric sample, SN~2017gci favours interaction over magnetar heating by a $\ln\mathcal B$ of 1147. The catalogue SED has three temporal basis centres, whereas this joint fit permits spectral variations on 10-day scales. The smooth-bolometric reconstruction shows that the observed bumps can be accommodated by a more detailed spectral model. A matched engine comparison with that model would be needed to determine how much of the catalogue preference comes from the allocation of variability between the spectrum and bolometric luminosity.

Even when interaction best describes the overall light curve, an individual rebrightening need not mark a new shock or shell. Likewise, a magnetar-powered transient can show bumps without variable energy injection. Photometric undulations alone are insufficient evidence for variability in the bolometric luminosity.

\section{Discussion}\label{sec:discussion}
We use light-curve fits to infer how much mass a progenitor ejected and how the explosion acquired its energy. Both inferences depend on how we model the spectrum. A restrictive SED can give a precise estimate of the initial explosion energy by tying the observed colours closely to the photospheric radius. Relaxing that assumption broadens the energy estimates. Some interaction fits still require hundreds of solar masses of swept-up material, and the energy supplied in some magnetar fits is difficult to reconcile with neutron-star rotation. These cases motivate testing the geometry of the interaction and how the central engine transfers energy to the ejecta.

\subsection{Relation to previous sample studies}
Earlier multicolour analyses inferred SLSN ejecta masses and magnetar properties~\citep{Nicholl2017,Chen2023,Gomez2024}. \citet{Blanchard2020} used the relation between these quantities to investigate progenitor angular momentum. We revisit the mass--engine association with dynamical ejecta acceleration, a free braking index and spectral freedom. Our matched fits isolate the spectral effect; comparisons with earlier work also involve different physics, priors and samples. For example, \citet{Gomez2024} report the magnetar fraction of the radiated energy, while we track the nickel mass fraction and the energy supplied by the engine.

We quantify the fitted-sample mass--engine relation using 2048 repetitions, each selecting one joint posterior draw per event and retaining its parameter covariance. The Spearman correlation between ejecta mass and total engine input has median $\rho=0.178$ with a central 90$\%$ range $[0.132,0.226]$ for cutoff spectra, compared with $0.196$ and $[0.131,0.259]$ for temperature-anchored flexible spectra. Both give a modest positive association, with no evidence here that spectral freedom weakens it. The intervals propagate individual posterior uncertainty.

Expressing the total engine input as an equivalent rotational period, $P_{\rm eq}=(2\pi^2 I/E_{\rm in})^{1/2}$ at fixed $I=10^{45}\,{\rm g\,cm^2}$, reverses the sign of the rank correlation with ejecta mass. We use this conversion to connect with previous spin--mass studies, without assuming that every fitted engine follows dipole spin-down. In 72 flexible fits and 53 cutoff fits, the median supplied energy exceeds $3\times10^{52}$ erg, approximately the rotational energy of a 1-ms neutron star with $I=1.5\times10^{45}\,{\rm g\,cm^2}$. If rotation supplies all of this energy, some fits may require birth periods below the breakup limit, which depends on neutron-star structure. These large energies could also reflect limitations in how the engine supplies and deposits energy in our model. The mass--braking-index correlation is weak under both prescriptions: median $\rho=-0.016$ (central 90$\%$ range $[-0.100,0.058]$) for cutoff spectra and $-0.056$ ($[-0.153,0.040]$) for flexible spectra.

We also repeat the comparison for the 44 objects whose flexible magnetar evidence exceeds both alternatives by more than five. We hold these identities fixed between prescriptions. In this subset the mass--equivalent-period rank correlation is $-0.195$ (central 90$\%$ interval $[-0.331,-0.071]$) for cutoff spectra and $-0.294$ ($[-0.445,-0.131]$) for flexible spectra. The overlapping intervals are consistent with a modest anticorrelation under either SED.

\subsection{Spectroscopic tests of power sources}
Broadband fits have long supported both interaction and central-engine interpretations~\citep{Chen2023}. For SN~2015bn, the photometric catalogue favours CSM over magnetar heating by a $\ln\mathcal B$ of 318.1, while the detailed magnetar fit reconstructs much of the observed spectral sequence. A more direct test would be to predict how line velocities and profiles evolve under each heating mechanism. The dynamical model still predicts an ejecta velocity, but the flexible SED weakens the link between colour and photospheric radius. To use a measured line velocity to test ejecta acceleration, we need to model where the line forms. Aspherical ejecta or CSM can also make line profiles depend on viewing angle.

GPU inference now makes these detailed comparisons practical~(\citealp{Grayling2026}; \citetalias{SarinAlvey_inprep}). Where transients have similar spectra, we can also use well-observed events to inform fits to objects with sparser coverage, as in the Type Ia analysis of \citet{SarinIaPopulation}. For SLSNe, it would be useful to test how much spectral evolution is shared across events before applying such constraints to photometric samples.

\subsection{Limitations and assumptions}
As with all Bayesian analyses we are still limited by model misspecification. In particular, while we have now relaxed the limiting assumptions of the SED, our bolometric models are not radiation-hydrodynamical simulations and make a number of simplifications such as spherical symmetry, grey opacity, or thin-shell interaction. Multidimensional simulations show how a central engine can drive mixing and aspherical expansion, which can change the light curves~\citep{ChenHydro2016,ChenHydro2020,SuzukiHydro2017,SuzukiHydro2019,SuzukiHydro2021}. These models underpin much of the existing work on SLSNe, so holding the bolometric model fixed lets us see how the assumed SED changes the physical interpretation. Our ejecta models are one-dimensional and use constant effective opacities. The evidence counts describe the fits to this sample under these assumptions. In particular, gamma-ray leakage and magnetar spin-down both affect the decline, so precise braking-index estimates would require allowing $\kappa_\gamma$ to vary.

Another limitation is on the data itself. Forward modelling depends on knowing the bandpass and magnitude system of each measurement. A heterogeneous compilation can mix natural and standard systems, different host-subtraction methods and filters with instrument-specific effects such as UVOT red leak. Instrument-dependent offsets~\citep{Stritzinger2002} can be coherent across epochs and absorbed into the inferred SED, since our error floor treats points independently. Throughput near filter edges matters in particular when redshift moves a strong feature such as [Ca\,\textsc{ii}] into or out of a band. We adopt the photometry compiled by \citet{Gomez2024}. For individual objects, this compilation can differ from the photometry used in dedicated studies~\citep{Fiore2021, Schulze2024}. The compilation can also omit observations that help distinguish models, as in the extended data and analyses of SN~2018ibb~\citep{Schulze2024,Moriya2026ibb}. Much of the compiled sample lacks good UV observations. Without such observations, the extinction and the spectral prior remain strongly coupled to the inferred bolometric luminosity. Our temperature-prior tests focus on extreme cases. However, strong theoretical motivation for the fraction of observed bolometric luminosity at different wavelength ranges via radiative transfer simulations~\citeg{Omand2023} would provide a strong anchor to our method.

\FloatBarrier
\section{Conclusions}\label{sec:conclusions}
We have jointly inferred the physical luminosity and spectral evolution of SLSNe while preserving the bolometric luminosity predicted by each physical model. Across 154 gold-sample objects, 144 favour a flexible SED over a cutoff blackbody. With the same magnetar physics, a typical inferred ejecta mass is 32$\%$ larger, its fractional uncertainty roughly doubles, and the initial energy increases by $0.59$ dex. Spectral assumptions change both the explosion properties and their apparent precision.

With a common flexible SED, 88 objects favour interaction and 66 favour magnetar heating; none of the objects favour radioactivity. The interaction interpretation implies substantial circumstellar reservoirs, with a median swept-up mass of $4.2\,\Msun$ and density profiles that can depart from a single power law. Both leading models nevertheless require extreme physical parameters for some events.

Joint spectroscopy and photometry extend these tests to spectral features. We reconstruct the evolution of SN~2015bn and predict excluded spectra. For SN~2017gci, we reproduce two optical rebrightenings and the spectral sequence with smooth bolometric decline. Photometric bumps can therefore arise from spectral evolution during smooth bolometric decline. Inferring that evolution alongside the explosion physics allows us to test both the source of a transient's luminosity and the origin of its observed structure.

\section*{Acknowledgements}
We are grateful to Conor Omand, Quentin Pognan, and Chris Irwin for valuable discussions. We acknowledge WISeREP and the observers who made these spectra available. The authors acknowledge the use of Claude (Anthropic) and Codex (OpenAI) to assist with analysis code, plotting scripts and drafting of the text. The authors take full responsibility for the content. NS is supported by the Kavli Foundation. MG is supported by the European Union's Horizon 2020 research and innovation programme under ERC Grant Agreement No.~101002652 (BayeSN; PI K.~Mandel).

\section*{Data availability}
The photometric sample is described by \citet{Gomez2024}. We retrieved the spectra from WISeREP~\citep{Yaron2012}; the fitted SN~2015bn spectra are credited in Section~\ref{sec:2015bn}. A searchable catalogue will be released at \url{https://github.com/nikhil-sarin/slsn-flexible-sed-catalogue}. This provides photometric fit plots for every event under all four catalogue models, together with machine-readable parameter summaries, credible intervals, Bayesian evidences and fit diagnostics. The release will contain summary products and several model-specific visualisations, rather than posterior samples. Posterior samples are available upon request to the corresponding author.

\section*{Software}
The analysis uses JAX~\citep{Bradbury2018}, native \program{redback-jax} bolometric models and Diffrax~\citep{Kidger2021}. GPU nested integration uses BlackJAX~\citep{Cabezas2024} and adapts the infrastructure of \citet{Yallup2026}. \program{Redback} provides related transient-inference infrastructure~\citep{Sarin2024}. The calculations use JAX and jaxlib 0.10.1.

\bibliographystyle{mnras}
\bibliography{references}
\appendix

\section{Models and priors}\label{app:priors}
\subsection{Physical and dust priors}
Table~\ref{tab:priors} states the shared baseline physical priors. Here $\mathcal U(a,b)$ is uniform in the given parameter. The cutoff model additionally uses $T_{\rm floor}\sim\mathcal U(1000,8000)$\,K. The cutoff and flexible fits share these physical and dust priors. Both allow the nickel mass implied by the priors on $f_{\rm Ni}$ and ejecta mass.
\begin{table}
\centering
\caption{Shared independent magnetar and dust priors. $t_{\rm first}$ is the first retained observer-frame photometric date.}\label{tab:priors}
\begin{tabular}{ll}\toprule
Parameter & Prior\\\midrule
$t_0$ (MJD) & $\mathcal U(t_{\rm first}-120,t_{\rm first}-1)$\\
$\Mej/\Msun$ & $\mathcal U(1,30)$\\
$\log_{10}(\Esn/{\rm erg})$ & $\mathcal U(49,53)$\\
$\log_{10}(L_0/{\rm erg\,s^{-1}})$ & $\mathcal U(43,46.5)$\\
$\tau_{\rm sd}$ (s) & $\mathcal U(10^4,10^8)$\\
$n$ & $\mathcal U(1.5,8)$\\
$A_V$ (mag) & $\mathcal U(0,2)$\\
$f_{\rm Ni}$ & $\mathrm{LogUniform}(10^{-4},0.6)$\\\bottomrule
\end{tabular}
\end{table}

\subsection{Circumstellar-density priors}
For the CSM fits, $\log_{10}(r_{\rm in}/{\rm cm})\sim\mathcal U(13.5,16.5)$, $\log_{10}(r_{\rm out}/r_{\rm in})\sim\mathcal U(0.2,3)$, $\log_{10}[\rho(r_{\rm in})/({\rm g\,cm^{-3}})]\sim\mathcal U(-22,-10)$ and $\epsilon\sim\mathcal U(0.05,1)$. The first log-density difference is uniform on $[-3.29,3.29]$; the six second differences have zero-mean Gaussian priors of width 1.08 truncated to $[-4.32,4.32]$. All logarithmic density differences use base ten.

\subsection{Spectral evolution and unobserved emission}
The catalogue fits allow broad changes in colour over time. We describe these departures from the thermal reference with 15 coefficients on a grid of three epochs (30, 81.24 and 220 rest-frame days after explosion) and five wavelengths spaced logarithmically from 1200 to 25\,000~\AA. The Gaussian basis functions overlap in log time and log wavelength, with widths set by their spacing. We normalise their weights so that the smooth component has the same prior variance at each point. The coefficients have zero-mean Gaussian priors with standard deviation 0.75, truncated to $[-4,4]$.

Smooth extensions beyond 1200 and 25\,000~\AA\ allow the UV and infrared to vary with log time. We bound the combined log-deformation to $\pm\ln2$ with a hyperbolic tangent before normalising the spectrum. The fraction of luminosity at poorly observed wavelengths still depends on the prior. We limit it to 1 per cent below 1000~\AA\ and 10 per cent above 25\,000~\AA\ by blending the spectrum with a cutoff blackbody whose temperature lies between 4000 and 15\,000~K. We normalise both spectra over the same 512-point grid from 100 to 100\,000~\AA\ so the blend preserves the bolometric luminosity. These limits leave the near-UV fraction free to vary.

For the joint fits, we add a wavelength-dependent field to resolve emission and absorption structure. We use 1280 coefficients with standard normal priors truncated to $[-4,4]$ to represent a Gaussian process with squared-exponential correlations. The characteristic wavelength scale is 80~\AA, and the time scale is 20 days for SN~2015bn and 10 days for SN~2017gci. SN~2015bn uses the catalogue deformation bound. For SN~2017gci we widen it to $\pm\ln4$.

The six extension parameters in Fig.~\ref{fig:calibration} control the UV and infrared departures from the smooth spectrum. The amplitudes at 10 days, $\ell_{\rm UV,0}$ and $\ell_{\rm IR,0}$, have $\mathcal N(-1,1.5^2)$ priors truncated to $[-6,4]$. Their log-time slopes $q_{\rm UV}$ and $q_{\rm IR}$ have $\mathcal N(0,0.75^2)$ priors truncated to $[-3,3]$. The UV blanketing strength $b_{\rm UV}$ is uniform on $[0,5]$, and the infrared curvature $s_{\rm IR}$ has a standard normal prior truncated to $[-3,3]$.

\subsection{Spectral and calibration priors}
For the catalogue and SN~2015bn, the thermal reference follows the model photosphere. We give its temperature floor a uniform prior from 1000 to 8000~K and allow a logarithmic temperature offset $\delta_T\sim\mathcal N(0,0.1^2)$, truncated to $[-0.3,0.3]$.

For SN~2017gci the thermal reference cools as a power law. We use uniform priors over $[3.5,4.5]$ in $\log_{10}(T_{\rm ref}/{\rm K})$ and $[-1,0]$ in the cooling exponent. For its empirical bolometric curve the priors are uniform over $[42,46]$ in $\log_{10}(L_{\rm peak}/{\rm erg\,s^{-1}})$, $[-100,60]$ in peak phase in days, and $[0.3,2.3]$ and $[1,3]$ in the base-ten log of the rise and decline times in days.

In the joint fits, each spectrum can have its own flux scale, colour tilt and additional scatter (equation~\ref{eq:specmodel}). We use zero-mean Gaussian priors for the log scale and tilt, with standard deviations 1 and 0.75 and bounds $[-5,5]$ and $[-3,3]$, respectively. We give the log scatter a uniform prior on $[-6,-1]$.


\section{Validation and sensitivity checks}
\subsection{Posterior coverage}\label{app:calibration}
\begin{figure*}
\centering
\includegraphics[width=.92\textwidth,trim=2bp 15bp 1bp 2bp,clip]{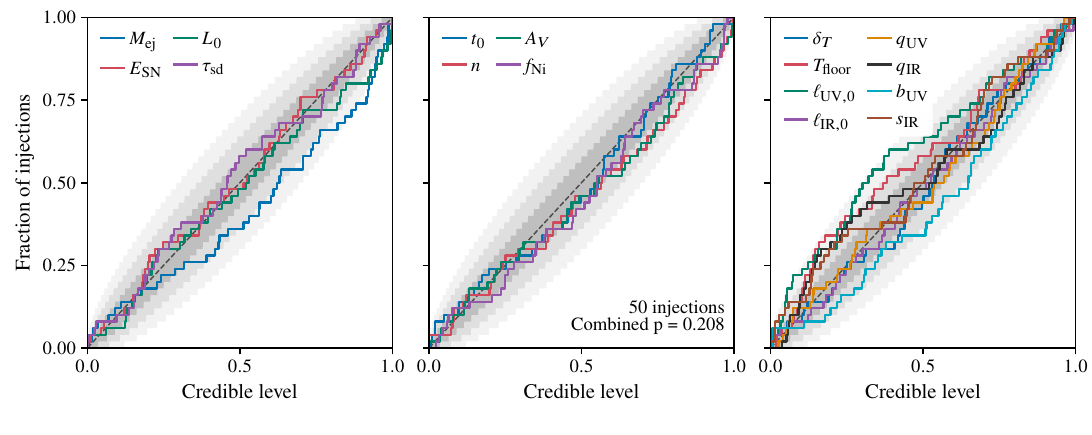}
\caption{Temperature-anchored 50-injection PP test using the same priors for generation and recovery and Gaussian flux uncertainties set by the observing templates. Left and centre: physical and host parameters. Right: temperature and spectral-tail parameters, defined in Appendix~\ref{app:priors}. Shading shows the 68, 95 and 99.7$\%$ binomial ranges expected for 50 injections. We omit the 15 smooth-SED coefficients from the figure and include all 31 parameters in the coverage summary.}\label{fig:calibration}
\par\vspace{1.0em}
\captionof{table}{Targeted cooler-floor sensitivity. Entries show primary-to-alternative posterior medians; UV refers to the latest exported epoch, in rest-frame days from first observation. The evidence contrast is alternative minus primary.}
\label{tab:uv-prior-sensitivity}
\begin{tabular}{llrrrrrr}
\toprule
Object & Model & Epoch (d) & UV fraction & $M_{\rm ej}/M_\odot$ & $M_{\rm Ni}/M_\odot$ & $\chi^2/N$ & $\Delta\ln Z$\\
\midrule
2018avk & MN & 185 & $0.255\to 0.008$ & $28.8\to 5.87$ & $0.0479\to 0.0363$ & $3.92\to 4.13$ & -69.68\\
2019szu & Arnett & 271 & $0.200\to 0.116$ & $30\to 30$ & $18\to 18$ & $3.57\to 3.76$ & -16.82\\
2019szu & MN & 271 & $0.388\to 0.156$ & $28.3\to 10.4$ & $0.212\to 0.0213$ & $1.40\to 1.88$ & -71.56\\
2020fvm & MN & 333 & $0.392\to 0.153$ & $25.4\to 9.09$ & $0.159\to 0.0322$ & $2.29\to 2.53$ & -59.65\\
2018ibb & MN & 385 & $0.295\to 0.112$ & $21.5\to 7.44$ & $0.093\to 0.0232$ & $0.96\to 1.20$ & -24.65\\
\bottomrule\end{tabular}

\end{figure*}

We use 50 prior-drawn magnetar-plus-nickel flexible-SED injections with actual template cadences and filters. We fix the flux uncertainties from each observing template before drawing its physical parameters:
\begin{equation}\label{eq:injectionnoise}
\sigma_{j,\rm inj}^2=\sigma_{j,\rm reported}^2+
\left[\frac{\ln10}{2.5}(0.05)F_{j,\rm template}\right]^2.
\end{equation}
Independent Gaussian noise with these fixed uncertainties is used in generation and recovery; negative flux realisations are retained. This design keeps the supplied uncertainties independent of the injected parameters. Generation and recovery use the same physical and spectral priors, including the log-uniform nickel fraction.

For each parameter, we use a one-sample Kolmogorov--Smirnov test to compare the posterior ranks with a uniform distribution. Combining the 31 $p$-values with Fisher's method gives $p=0.2083$. The tests share the same injections, so we use this value as a descriptive summary of coverage.

\subsection{Temperature-prior sensitivity}\label{app:uv-sensitivity}
We identify 31 fits in 27 gold-sample objects with effective temperature-floor medians above 8000 K and predictions beyond 100 rest-frame days without UV observations within five days. For five cases we replace the prior with $T_{\rm floor,eff}\sim\mathcal U(1000,7000)$ K, setting $T_{\rm floor}=T_{\rm floor,eff}\exp(-\delta_T)$ and preserving the physical priors and likelihood. Table~\ref{tab:uv-prior-sensitivity} gives the changes in mass, UV fraction, fit quality and evidence.

The late colours of SN~2019szu provide a useful comparison. Fitting a cutoff thermal spectrum to six band averages within five days gives an intrinsic 1000--3000~\AA\ fraction of 0.44 at 209 days, at zero host extinction ($\chi^2=1.8$). Subtracting an assumed $10\%$ host contribution from the UVOT photometry of \citet{Chen2023Photometry} changes this to 0.42. These estimates depend on the thermal extrapolation.

\subsection{Joint spectroscopy}\label{app:joint-diagnostics}
We use 650 wavelength bins selected at uniform index intervals per spectrum between 3000 and 9500\,\AA\ in the rest frame, after applying fixed masks. For SN~2015bn these exclude the observed-frame telluric intervals 6860--6960 and 7580--7700~\AA, narrow host-line regions and the spectrum edges; these pixels do not enter the likelihood. We use the reduced spectra rather than fitting a telluric component. Supplied fractional errors are clipped to $0.08$--$2$ and for bins where no errors are available we adopt $0.08$. We add a further $0.08$ in quadrature and use the resulting fractional error as $\sigma_\ell$. This is an adopted continuum-error prescription. We treat the retained wavelength samples as independent, so this likelihood does not capture correlations introduced by spectral reduction or calibration.

The SN~2015bn reconstruction uses two chains, with Hamiltonian Monte Carlo (HMC) updates of the spectral parameters and Metropolis updates of seven engine parameters. We use 1024 warmup sweeps before retaining samples. We retain 4096 draws per chain. The sampler does not estimate a Bayesian evidence. The photometric $\chi^2/N$ of the predictive median is 1.96; median absolute fractional residuals for the seven calibrated spectra range from 1.3 to 7.1$\%$. The plotted intervals combine equal numbers of retained predictions and include uncertainty in the calibration of fitted spectra; the relative probabilities of distinct physical solutions remain uncertain.

The excluded SN~2015bn spectra test interpolation across different gaps: the early epoch is close to a fitted spectrum, while the late prediction retains a small flux mismatch. 

For SN~2017gci we use two No-U-Turn Sampler (NUTS) chains, each with 1024 warmup and 4096 retained draws. The GCI fit assigns 37--65$\%$ of the luminosity below 3000~\AA\ at 100--170 days. Fixing host extinction to zero gives 8--33$\%$ and photometric $\chi^2/N=3.25$, compared with 2.83 when extinction is free. The optimisation with extinction fixed did not fully converge.

\subsection{Catalogue sampling and prior sensitivity}\label{app:stronger}
The flexible catalogue fits use 512 live points and up to two seeds. The SN~2018kyt Arnett evidence includes a targeted run with 4096 live points as the first analysis did not have a stable evidence across seeds. Appendix~\ref{app:calibration} gives the flexible-magnetar injection test.

We use single precision for spectral projections and magnetar dynamics, and double precision for evidence accumulation. A double-precision check of 256 PTF12dam posterior draws changed $\ln Z$ by $-0.013$ and retained 97.5$\%$ effective sample size under likelihood-ratio weighting. 

We test a log-uniform spin-down prior by reweighting the full weighted flexible-magnetar posteriors. For the same bounds $a=10^4$ and $b=10^8$ seconds,
\begin{equation}
\ln Z_{\rm new}-\ln Z_{\rm old}=\ln\left\langle\frac{b-a}{\tau_{\rm sd}\ln(b/a)}\right\rangle_{\rm old}.
\end{equation}
The shifts range from $-2.18$ to $1.98$, with median $-1.01$, and reweighted effective sample sizes exceed 304 for every object. This calculation depends on the sampled posterior support and cannot recover missed modes. CSM and Arnett priors and evidences are unchanged.

\onecolumn
\section{Sample and catalogue}\label{app:individual}\label{app:full-catalogue}
The initial sample selection required a measured redshift, pre- and post-peak observations, at least three bands and at least 35 archived measurements. We motivated the sampling thresholds with simulated Arnett light curves in \program{Redback}, using Gaussian noise, a known explosion time and representative parameters from \citet{Gomez2024}. Varying the number of measurements and optical bands, we compared magnetar and Arnett evidences to select the three-band, 35-measurement minimum. Of the 262 parent objects, three lacked a redshift, 18 lacked pre- or post-peak coverage, nine had only one band, four had only two bands and 26 had fewer than 35 measurements. These categories overlap: 50 distinct objects were removed, leaving 212. Requiring the gold classification from~\citet{Gomez2024} removes 44 silver and 14 bronze objects from this fitted list, leaving 154.

The online catalogue supplies all four model fits and full parameter and evidence tables for the 154 gold objects. Tables~\ref{tab:current-campaign} and~\ref{tab:model-specific-catalogue} give the preferred-model parameters and evidence comparisons for all 154 objects. Joint spectroscopy fits are separate from these photometric catalogue fits.

\begingroup
\fontsize{8.5}{10}\selectfont
\setlength{\tabcolsep}{3pt}
\setlength{\LTcapwidth}{\textwidth}
\renewcommand{\arraystretch}{1.3}
\begin{longtable}{@{}llrrrrrrr@{}}
\caption{Shared physical properties and model comparisons for all 154 gold-sample objects. Values are posterior medians with central 68 per cent intervals from the highest-evidence flexible model. MN, CSM and A denote magnetar-plus-nickel, interaction-plus-nickel and Arnett heating. Masses are in $\Msun$, energies in erg and $A_V$ in magnitudes. $\ln B_{\rm best/next}$ compares the selected model with the model in the Next column. $\ln B_{\rm flex/cut}$ compares flexible and cutoff SEDs within the magnetar-plus-nickel model for every object; positive values favour the flexible SED.}\label{tab:current-campaign}\\
\toprule
Object & Model & $M_{\rm ej}$ & $\log_{10} E_{\rm SN}$ & $M_{\rm Ni}$ & $A_V$ & $\ln B_{\rm best/next}$ & Next & $\ln B_{\rm flex/cut}$\\\midrule
\endfirsthead
\multicolumn{9}{l}{Table~\ref{tab:current-campaign} continued.}\\
\toprule
Object & Model & $M_{\rm ej}$ & $\log_{10} E_{\rm SN}$ & $M_{\rm Ni}$ & $A_V$ & $\ln B_{\rm best/next}$ & Next & $\ln B_{\rm flex/cut}$\\\midrule
\endhead
\bottomrule\endfoot
2007bi & CSM & $25.48_{-2.88}^{+2.63}$ & $51.50_{-0.11}^{+0.18}$ & $5.08_{-0.56}^{+0.65}$ & $0.122_{-0.091}^{+0.144}$ & $33.9$ & MN & $42.0$\\
2010gx & MN & $1.67_{-0.13}^{+0.16}$ & $51.17_{-0.09}^{+0.09}$ & $0.01_{-0.01}^{+0.05}$ & $0.044_{-0.029}^{+0.059}$ & $19.1$ & CSM & $96.0$\\
2010hy & CSM & $27.79_{-2.23}^{+1.59}$ & $51.78_{-0.11}^{+0.13}$ & $7.58_{-1.40}^{+1.78}$ & $0.332_{-0.200}^{+0.221}$ & $41.2$ & MN & $19.7$\\
2010kd & CSM & $3.01_{-0.32}^{+0.41}$ & $51.79_{-0.08}^{+0.09}$ & $0.02_{-0.02}^{+0.30}$ & $0.362_{-0.080}^{+0.081}$ & $82.7$ & MN & $525.6$\\
2010md & CSM & $4.69_{-0.77}^{+1.36}$ & $51.21_{-0.15}^{+0.16}$ & $0.06_{-0.06}^{+0.30}$ & $0.385_{-0.238}^{+0.301}$ & $61.6$ & A & $34.1$\\
2011ke & CSM & $23.24_{-3.10}^{+2.83}$ & $51.68_{-0.05}^{+0.07}$ & $0.44_{-0.08}^{+0.05}$ & $0.049_{-0.035}^{+0.053}$ & $57.4$ & MN & $14.4$\\
2011kg & MN & $1.14_{-0.08}^{+0.11}$ & $50.60_{-0.08}^{+0.09}$ & $0.08_{-0.07}^{+0.27}$ & $0.122_{-0.054}^{+0.053}$ & $21.0$ & CSM & $16.0$\\
2012il & CSM & $23.20_{-8.85}^{+4.82}$ & $51.99_{-0.29}^{+0.18}$ & $1.09_{-1.07}^{+1.66}$ & $0.759_{-0.532}^{+0.243}$ & $8.6$ & MN & $25.3$\\
2013dg & MN & $1.13_{-0.10}^{+0.18}$ & $50.40_{-0.62}^{+0.31}$ & $0.01_{-0.01}^{+0.07}$ & $0.128_{-0.094}^{+0.184}$ & $2.5$ & CSM & $8.4$\\
2015bn & CSM & $20.62_{-1.65}^{+1.96}$ & $51.58_{-0.05}^{+0.06}$ & $10.09_{-0.72}^{+0.73}$ & $0.019_{-0.014}^{+0.027}$ & $318.1$ & MN & $548.8$\\
2016ard & CSM & $20.53_{-6.36}^{+5.65}$ & $51.90_{-0.13}^{+0.12}$ & $0.07_{-0.06}^{+0.34}$ & $0.103_{-0.069}^{+0.108}$ & $38.7$ & MN & $51.3$\\
2016eay & CSM & $23.87_{-3.90}^{+3.39}$ & $52.42_{-0.10}^{+0.09}$ & $5.15_{-4.09}^{+1.57}$ & $0.003_{-0.002}^{+0.005}$ & $21.2$ & MN & $-44.9$\\
2016inl & MN & $20.90_{-10.33}^{+6.30}$ & $52.43_{-0.77}^{+0.29}$ & $0.02_{-0.02}^{+0.17}$ & $0.169_{-0.124}^{+0.238}$ & $6.4$ & CSM & $8.6$\\
2017dwh & MN & $2.55_{-0.86}^{+1.31}$ & $51.34_{-0.45}^{+0.36}$ & $0.01_{-0.01}^{+0.07}$ & $1.389_{-0.449}^{+0.338}$ & $0.2$ & CSM & $0.9$\\
2017egm & CSM & $20.11_{-4.68}^{+4.96}$ & $52.34_{-0.15}^{+0.14}$ & $3.07_{-0.94}^{+1.41}$ & $0.060_{-0.043}^{+0.065}$ & $28.9$ & MN & $5.1$\\
2017ens & CSM & $1.61_{-0.34}^{+0.47}$ & $51.44_{-0.11}^{+0.12}$ & $0.01_{-0.01}^{+0.09}$ & $0.076_{-0.038}^{+0.043}$ & $200.9$ & MN & $474.6$\\
2017gci & CSM & $27.66_{-0.70}^{+0.84}$ & $51.28_{-0.01}^{+0.02}$ & $0.26_{-0.00}^{+0.01}$ & $0.028_{-0.011}^{+0.013}$ & $1147.0$ & MN & $649.3$\\
2018avk & CSM & $22.32_{-2.70}^{+2.41}$ & $52.77_{-0.14}^{+0.11}$ & $7.77_{-1.03}^{+1.44}$ & $0.174_{-0.113}^{+0.131}$ & $125.9$ & MN & $71.7$\\
2018bgv & CSM & $4.17_{-0.69}^{+0.64}$ & $52.08_{-0.07}^{+0.09}$ & $1.59_{-0.71}^{+0.40}$ & $0.030_{-0.022}^{+0.046}$ & $176.4$ & MN & $530.0$\\
2018bsz & CSM & $24.43_{-2.49}^{+2.69}$ & $52.06_{-0.11}^{+0.11}$ & $2.46_{-0.09}^{+0.09}$ & $0.527_{-0.063}^{+0.061}$ & $281.0$ & MN & $966.2$\\
2018bym & CSM & $11.28_{-1.77}^{+2.45}$ & $52.08_{-0.12}^{+0.12}$ & $0.03_{-0.02}^{+0.17}$ & $0.316_{-0.139}^{+0.137}$ & $35.4$ & MN & $255.8$\\
2018cxa & CSM & $20.99_{-7.30}^{+5.78}$ & $52.24_{-0.15}^{+0.12}$ & $0.71_{-0.56}^{+0.89}$ & $0.156_{-0.110}^{+0.140}$ & $8.8$ & MN & $10.5$\\
2018ffj & CSM & $17.18_{-4.04}^{+5.42}$ & $52.35_{-0.22}^{+0.22}$ & $0.07_{-0.06}^{+0.39}$ & $0.694_{-0.292}^{+0.239}$ & $115.2$ & MN & $162.9$\\
2018ffs & MN & $1.75_{-0.31}^{+0.88}$ & $50.47_{-0.64}^{+0.65}$ & $0.01_{-0.00}^{+0.07}$ & $0.415_{-0.203}^{+0.217}$ & $5.7$ & CSM & $3.2$\\
2018gft & CSM & $24.21_{-3.37}^{+2.68}$ & $52.02_{-0.05}^{+0.16}$ & $0.20_{-0.19}^{+1.57}$ & $0.088_{-0.063}^{+0.155}$ & $20.8$ & MN & $298.3$\\
2018hpq & CSM & $14.67_{-3.69}^{+3.77}$ & $52.10_{-0.22}^{+0.19}$ & $6.94_{-2.24}^{+2.11}$ & $0.829_{-0.271}^{+0.197}$ & $7.9$ & MN & $57.3$\\
2018hti & CSM & $27.91_{-0.90}^{+0.86}$ & $52.60_{-0.03}^{+0.02}$ & $15.86_{-0.62}^{+0.56}$ & $0.144_{-0.014}^{+0.015}$ & $441.6$ & MN & $1605.9$\\
2018ibb & MN & $21.51_{-1.61}^{+1.88}$ & $52.02_{-0.08}^{+0.09}$ & $0.09_{-0.08}^{+1.40}$ & $0.154_{-0.079}^{+0.084}$ & $13.8$ & CSM & $461.0$\\
2018kyt & CSM & $25.91_{-5.43}^{+2.76}$ & $51.31_{-0.10}^{+0.10}$ & $1.67_{-0.14}^{+0.25}$ & $0.101_{-0.071}^{+0.129}$ & $199.6$ & MN & $162.7$\\
2018lfd & MN & $2.28_{-0.28}^{+1.03}$ & $50.22_{-0.81}^{+1.07}$ & $0.03_{-0.03}^{+0.37}$ & $0.086_{-0.064}^{+0.118}$ & $4.2$ & CSM & $28.6$\\
2018lfe & MN & $1.55_{-0.42}^{+1.12}$ & $50.90_{-1.04}^{+0.67}$ & $0.01_{-0.01}^{+0.18}$ & $0.130_{-0.092}^{+0.174}$ & $7.2$ & CSM & $1.5$\\
2018lzv & CSM & $18.79_{-5.66}^{+5.86}$ & $52.05_{-0.18}^{+0.18}$ & $0.13_{-0.13}^{+2.05}$ & $0.262_{-0.159}^{+0.219}$ & $9.6$ & MN & $28.6$\\
2018lzx & CSM & $21.49_{-4.25}^{+4.10}$ & $51.92_{-0.08}^{+0.10}$ & $0.19_{-0.18}^{+1.76}$ & $0.111_{-0.075}^{+0.143}$ & $8.6$ & MN & $91.9$\\
2019aamp & MN & $6.42_{-2.33}^{+4.71}$ & $51.99_{-0.87}^{+0.47}$ & $0.03_{-0.03}^{+0.62}$ & $0.899_{-0.282}^{+0.211}$ & $5.5$ & CSM & $3.0$\\
2019aamq & MN & $6.14_{-0.96}^{+1.66}$ & $50.27_{-0.77}^{+0.72}$ & $0.08_{-0.08}^{+0.81}$ & $0.456_{-0.298}^{+0.375}$ & $6.8$ & CSM & $5.3$\\
2019aamr & MN & $1.71_{-0.57}^{+1.39}$ & $51.21_{-0.55}^{+0.63}$ & $0.02_{-0.02}^{+0.30}$ & $0.172_{-0.117}^{+0.191}$ & $6.0$ & CSM & $-0.9$\\
2019aams & MN & $2.73_{-1.26}^{+2.27}$ & $51.52_{-1.36}^{+0.66}$ & $0.03_{-0.02}^{+0.38}$ & $0.128_{-0.095}^{+0.176}$ & $5.2$ & CSM & $0.1$\\
2019aamt & CSM & $9.08_{-4.33}^{+6.82}$ & $51.51_{-0.28}^{+0.21}$ & $0.04_{-0.03}^{+0.25}$ & $0.141_{-0.089}^{+0.131}$ & $4.8$ & MN & $28.2$\\
2019aamu & MN & $3.79_{-0.86}^{+3.65}$ & $50.36_{-0.90}^{+1.01}$ & $0.02_{-0.02}^{+0.35}$ & $0.656_{-0.439}^{+0.382}$ & $1.9$ & A & $0.4$\\
2019aamv & CSM & $25.81_{-3.90}^{+2.60}$ & $52.08_{-0.13}^{+0.15}$ & $0.03_{-0.02}^{+0.34}$ & $0.469_{-0.146}^{+0.140}$ & $1.0$ & MN & $70.4$\\
2019aamx & MN & $3.86_{-0.70}^{+1.37}$ & $50.19_{-0.73}^{+0.82}$ & $0.03_{-0.03}^{+0.53}$ & $0.246_{-0.169}^{+0.221}$ & $7.0$ & CSM & $0.5$\\
2019bgu & MN & $1.90_{-0.47}^{+1.00}$ & $50.99_{-0.37}^{+0.46}$ & $0.01_{-0.01}^{+0.12}$ & $0.170_{-0.125}^{+0.197}$ & $1.6$ & CSM & $-2.7$\\
2019cca & MN & $1.90_{-0.25}^{+0.93}$ & $50.09_{-0.62}^{+0.64}$ & $0.01_{-0.01}^{+0.21}$ & $0.156_{-0.108}^{+0.168}$ & $4.1$ & CSM & $8.4$\\
2019cdt & CSM & $15.53_{-9.10}^{+8.38}$ & $52.48_{-0.35}^{+0.26}$ & $0.25_{-0.24}^{+1.96}$ & $0.545_{-0.365}^{+0.486}$ & $9.1$ & MN & $18.1$\\
2019cwu & MN & $2.29_{-0.46}^{+1.38}$ & $50.72_{-0.81}^{+0.66}$ & $0.03_{-0.02}^{+0.46}$ & $0.454_{-0.238}^{+0.231}$ & $8.7$ & CSM & $11.8$\\
2019dgr & MN & $1.87_{-0.47}^{+8.32}$ & $50.50_{-0.80}^{+1.95}$ & $0.01_{-0.01}^{+0.20}$ & $0.200_{-0.132}^{+0.142}$ & $4.9$ & CSM & $0.1$\\
2019dlr & MN & $2.10_{-0.59}^{+1.61}$ & $50.75_{-1.03}^{+0.76}$ & $0.01_{-0.01}^{+0.31}$ & $0.564_{-0.299}^{+0.288}$ & $8.1$ & A & $8.4$\\
2019enz & MN & $3.07_{-0.78}^{+1.16}$ & $52.12_{-0.27}^{+0.27}$ & $0.02_{-0.02}^{+0.26}$ & $0.227_{-0.153}^{+0.205}$ & $1.9$ & CSM & $15.2$\\
2019eot & CSM & $17.83_{-2.42}^{+2.39}$ & $52.39_{-0.12}^{+0.11}$ & $10.19_{-1.30}^{+1.31}$ & $0.057_{-0.042}^{+0.063}$ & $12.7$ & MN & $127.5$\\
2019gfm & CSM & $6.40_{-1.69}^{+3.85}$ & $51.51_{-0.23}^{+0.21}$ & $0.02_{-0.01}^{+0.12}$ & $0.628_{-0.194}^{+0.139}$ & $3.5$ & MN & $20.3$\\
2019gqi & MN & $1.70_{-0.46}^{+1.48}$ & $50.82_{-0.95}^{+0.71}$ & $0.02_{-0.02}^{+0.28}$ & $0.248_{-0.146}^{+0.163}$ & $8.5$ & CSM & $2.8$\\
2019hno & CSM & $11.70_{-4.12}^{+4.45}$ & $51.82_{-0.25}^{+0.21}$ & $3.20_{-1.92}^{+1.06}$ & $0.243_{-0.155}^{+0.195}$ & $5.5$ & MN & $7.2$\\
2019kcy & MN & $3.38_{-0.78}^{+3.03}$ & $51.07_{-1.04}^{+0.71}$ & $0.04_{-0.04}^{+0.54}$ & $0.221_{-0.131}^{+0.144}$ & $6.5$ & CSM & $3.4$\\
2019kwq & CSM & $22.69_{-3.58}^{+3.39}$ & $52.41_{-0.18}^{+0.13}$ & $0.02_{-0.02}^{+1.46}$ & $0.385_{-0.078}^{+0.101}$ & $2.7$ & MN & $30.2$\\
2019kws & CSM & $13.18_{-4.25}^{+6.25}$ & $51.86_{-0.18}^{+0.24}$ & $1.79_{-1.29}^{+2.09}$ & $0.437_{-0.281}^{+0.369}$ & $1.2$ & A & $8.7$\\
2019kwt & CSM & $20.41_{-4.86}^{+5.44}$ & $52.06_{-0.14}^{+0.16}$ & $0.54_{-0.52}^{+5.13}$ & $0.269_{-0.187}^{+0.288}$ & $21.1$ & MN & $6.9$\\
2019kwu & MN & $3.06_{-0.94}^{+1.32}$ & $51.82_{-0.41}^{+0.35}$ & $0.02_{-0.01}^{+0.37}$ & $0.078_{-0.057}^{+0.117}$ & $4.8$ & CSM & $-1.7$\\
2019lsq & CSM & $26.80_{-4.18}^{+2.41}$ & $52.01_{-0.08}^{+0.08}$ & $0.17_{-0.16}^{+0.48}$ & $0.400_{-0.071}^{+0.068}$ & $123.9$ & MN & $419.1$\\
2019neq & CSM & $4.74_{-0.51}^{+0.70}$ & $51.47_{-0.07}^{+0.06}$ & $0.01_{-0.01}^{+0.02}$ & $0.385_{-0.022}^{+0.023}$ & $136.5$ & MN & $189.1$\\
2019nhs & MN & $1.35_{-0.08}^{+0.10}$ & $49.53_{-0.33}^{+0.40}$ & $0.02_{-0.02}^{+0.21}$ & $0.076_{-0.055}^{+0.104}$ & $4.2$ & CSM & $19.5$\\
2019otl & MN & $8.24_{-2.13}^{+3.77}$ & $51.08_{-1.19}^{+0.81}$ & $0.06_{-0.06}^{+0.98}$ & $0.234_{-0.165}^{+0.274}$ & $5.6$ & CSM & $3.0$\\
2019pud & CSM & $12.83_{-5.67}^{+7.99}$ & $51.84_{-0.26}^{+0.35}$ & $0.78_{-0.62}^{+1.45}$ & $0.418_{-0.318}^{+0.371}$ & $6.1$ & MN & $4.5$\\
2019sgg & MN & $4.36_{-0.82}^{+3.66}$ & $50.45_{-0.77}^{+1.51}$ & $0.04_{-0.04}^{+0.72}$ & $0.154_{-0.104}^{+0.125}$ & $1.5$ & CSM & $26.8$\\
2019sgh & CSM & $19.25_{-5.75}^{+4.57}$ & $51.95_{-0.22}^{+0.17}$ & $0.26_{-0.23}^{+0.82}$ & $0.304_{-0.181}^{+0.177}$ & $7.1$ & MN & $23.0$\\
2019szu & CSM & $23.27_{-5.30}^{+4.23}$ & $51.90_{-0.12}^{+0.13}$ & $8.55_{-3.09}^{+3.12}$ & $0.145_{-0.078}^{+0.074}$ & $12.1$ & MN & $398.4$\\
2019ujb & CSM & $9.65_{-4.97}^{+5.82}$ & $52.06_{-0.21}^{+0.15}$ & $0.17_{-0.16}^{+3.23}$ & $0.538_{-0.300}^{+0.951}$ & $35.4$ & MN & $113.5$\\
2019vvc & MN & $2.62_{-0.23}^{+0.29}$ & $50.02_{-0.65}^{+0.59}$ & $0.01_{-0.01}^{+0.28}$ & $0.105_{-0.076}^{+0.130}$ & $10.9$ & CSM & $18.6$\\
2019xaq & CSM & $19.83_{-6.65}^{+5.65}$ & $51.78_{-0.14}^{+0.19}$ & $0.74_{-0.61}^{+0.52}$ & $0.254_{-0.153}^{+0.258}$ & $1.5$ & MN & $3.8$\\
2019xdy & MN & $1.66_{-0.24}^{+0.47}$ & $49.81_{-0.49}^{+0.69}$ & $0.01_{-0.01}^{+0.14}$ & $0.272_{-0.166}^{+0.203}$ & $8.7$ & A & $1.7$\\
2019zbv & MN & $6.21_{-2.49}^{+1.40}$ & $51.89_{-0.87}^{+0.23}$ & $0.09_{-0.08}^{+0.96}$ & $0.603_{-0.226}^{+0.191}$ & $4.3$ & CSM & $10.2$\\
2019zeu & MN & $1.65_{-0.18}^{+0.27}$ & $50.07_{-0.62}^{+0.55}$ & $0.01_{-0.01}^{+0.21}$ & $0.239_{-0.117}^{+0.116}$ & $3.3$ & CSM & $14.7$\\
2020abjc & CSM & $12.76_{-5.75}^{+8.41}$ & $51.84_{-0.20}^{+0.25}$ & $0.06_{-0.06}^{+1.00}$ & $0.115_{-0.082}^{+0.130}$ & $180.4$ & MN & $443.3$\\
2020adkm & MN & $7.08_{-1.31}^{+1.70}$ & $50.33_{-0.81}^{+0.66}$ & $0.05_{-0.05}^{+0.92}$ & $0.237_{-0.155}^{+0.191}$ & $3.7$ & CSM & $60.5$\\
2020afag & CSM & $22.23_{-3.55}^{+3.55}$ & $51.92_{-0.11}^{+0.12}$ & $0.13_{-0.11}^{+1.20}$ & $0.180_{-0.101}^{+0.091}$ & $9.8$ & MN & $14.2$\\
2020afah & CSM & $8.09_{-2.67}^{+4.38}$ & $52.16_{-0.18}^{+0.19}$ & $0.12_{-0.11}^{+0.77}$ & $0.243_{-0.168}^{+0.187}$ & $7.7$ & MN & $24.1$\\
2020ank & CSM & $11.21_{-1.68}^{+3.35}$ & $52.50_{-0.12}^{+0.09}$ & $0.03_{-0.02}^{+0.15}$ & $0.048_{-0.034}^{+0.059}$ & $0.7$ & MN & $127.6$\\
2020aup & CSM & $15.32_{-7.95}^{+7.53}$ & $51.68_{-0.23}^{+0.28}$ & $0.14_{-0.14}^{+2.17}$ & $0.226_{-0.148}^{+0.232}$ & $0.1$ & MN & $4.0$\\
2020auv & CSM & $27.85_{-2.43}^{+1.56}$ & $52.21_{-0.11}^{+0.09}$ & $8.94_{-1.43}^{+2.28}$ & $0.251_{-0.167}^{+0.202}$ & $40.4$ & MN & $130.9$\\
2020dlb & MN & $2.91_{-0.21}^{+0.21}$ & $49.76_{-0.46}^{+0.45}$ & $0.01_{-0.01}^{+0.21}$ & $0.019_{-0.014}^{+0.026}$ & $5.6$ & CSM & $14.5$\\
2020exj & CSM & $18.83_{-5.99}^{+5.97}$ & $51.94_{-0.19}^{+0.18}$ & $0.72_{-0.29}^{+0.31}$ & $0.212_{-0.147}^{+0.250}$ & $5.1$ & MN & $13.5$\\
2020fvm & CSM & $28.13_{-1.48}^{+1.14}$ & $51.47_{-0.06}^{+0.05}$ & $12.91_{-1.12}^{+0.94}$ & $0.052_{-0.033}^{+0.038}$ & $260.8$ & MN & $441.5$\\
2020htd & CSM & $7.66_{-2.09}^{+5.94}$ & $51.81_{-0.14}^{+0.16}$ & $0.30_{-0.29}^{+5.18}$ & $0.157_{-0.112}^{+0.149}$ & $1.0$ & MN & $23.3$\\
2020iyj & MN & $3.50_{-1.23}^{+2.67}$ & $51.23_{-1.28}^{+0.66}$ & $0.05_{-0.05}^{+0.88}$ & $0.249_{-0.156}^{+0.263}$ & $1.4$ & CSM & $0.4$\\
2020jii & MN & $1.99_{-0.30}^{+0.81}$ & $50.27_{-0.79}^{+0.91}$ & $0.02_{-0.01}^{+0.25}$ & $0.080_{-0.059}^{+0.110}$ & $7.7$ & CSM & $4.7$\\
2020kox & CSM & $18.34_{-7.48}^{+5.72}$ & $51.93_{-0.13}^{+0.13}$ & $0.14_{-0.12}^{+1.34}$ & $0.167_{-0.095}^{+0.127}$ & $9.0$ & MN & $52.6$\\
2020qef & CSM & $17.17_{-6.33}^{+6.41}$ & $51.75_{-0.17}^{+0.18}$ & $0.98_{-0.93}^{+1.92}$ & $0.505_{-0.280}^{+0.263}$ & $22.1$ & MN & $20.2$\\
2020qlb & CSM & $29.20_{-1.08}^{+0.58}$ & $52.47_{-0.03}^{+0.04}$ & $2.55_{-0.33}^{+0.34}$ & $0.013_{-0.009}^{+0.015}$ & $594.7$ & MN & $355.1$\\
2020rmv & CSM & $16.34_{-4.23}^{+5.03}$ & $52.03_{-0.17}^{+0.15}$ & $1.93_{-1.52}^{+4.04}$ & $0.730_{-0.238}^{+0.222}$ & $30.6$ & MN & $129.2$\\
2020tcw & CSM & $15.46_{-2.61}^{+3.47}$ & $51.36_{-0.12}^{+0.15}$ & $0.77_{-0.08}^{+0.08}$ & $0.084_{-0.057}^{+0.079}$ & $142.5$ & MN & $63.9$\\
2020uew & CSM & $9.49_{-3.23}^{+3.50}$ & $52.10_{-0.22}^{+0.20}$ & $0.05_{-0.05}^{+0.92}$ & $0.852_{-0.316}^{+0.272}$ & $10.0$ & MN & $137.7$\\
2020vpg & MN & $7.48_{-1.61}^{+2.23}$ & $51.92_{-0.29}^{+0.29}$ & $3.06_{-0.71}^{+0.88}$ & $0.220_{-0.148}^{+0.231}$ & $0.6$ & A & $2.9$\\
2020wnt & CSM & $3.87_{-0.21}^{+0.17}$ & $51.23_{-0.07}^{+0.06}$ & $1.03_{-0.05}^{+0.07}$ & $0.013_{-0.009}^{+0.017}$ & $1342.0$ & MN & $747.4$\\
2020xga & CSM & $16.15_{-6.43}^{+8.26}$ & $52.14_{-0.21}^{+0.22}$ & $0.19_{-0.17}^{+1.92}$ & $0.242_{-0.167}^{+0.189}$ & $3.9$ & MN & $4.6$\\
2020xgd & MN & $1.40_{-0.23}^{+0.90}$ & $50.31_{-0.86}^{+1.02}$ & $0.01_{-0.01}^{+0.22}$ & $0.094_{-0.067}^{+0.133}$ & $5.5$ & CSM & $1.5$\\
2020xkv & CSM & $26.80_{-2.97}^{+2.24}$ & $51.16_{-0.14}^{+0.15}$ & $12.33_{-1.81}^{+1.95}$ & $0.181_{-0.116}^{+0.154}$ & $8.0$ & MN & $8.1$\\
2020znr & CSM & $25.43_{-5.11}^{+3.11}$ & $51.90_{-0.17}^{+0.13}$ & $0.12_{-0.11}^{+1.17}$ & $0.107_{-0.079}^{+0.132}$ & $8.5$ & MN & $1963.0$\\
2020zzb & MN & $2.54_{-0.40}^{+0.55}$ & $49.58_{-0.40}^{+0.55}$ & $0.02_{-0.02}^{+0.26}$ & $0.372_{-0.231}^{+0.262}$ & $7.9$ & A & $1.2$\\
2021bnw & CSM & $15.24_{-2.90}^{+3.80}$ & $51.33_{-0.10}^{+0.11}$ & $0.04_{-0.03}^{+0.19}$ & $0.098_{-0.066}^{+0.094}$ & $109.3$ & MN & $787.6$\\
2021een & CSM & $22.02_{-5.72}^{+4.87}$ & $51.98_{-0.17}^{+0.17}$ & $1.26_{-0.42}^{+0.49}$ & $0.183_{-0.129}^{+0.207}$ & $9.5$ & MN & $18.3$\\
2021ejo & MN & $6.15_{-1.40}^{+2.55}$ & $50.54_{-0.79}^{+0.84}$ & $0.06_{-0.05}^{+0.71}$ & $0.435_{-0.284}^{+0.361}$ & $6.5$ & CSM & $8.8$\\
2021ek & CSM & $3.04_{-0.81}^{+1.80}$ & $51.64_{-0.18}^{+0.20}$ & $0.02_{-0.02}^{+0.20}$ & $0.324_{-0.183}^{+0.199}$ & $24.4$ & MN & $29.7$\\
2021fpl & CSM & $21.63_{-5.34}^{+5.18}$ & $51.99_{-0.16}^{+0.25}$ & $0.14_{-0.13}^{+1.34}$ & $0.299_{-0.207}^{+0.323}$ & $46.5$ & MN & $67.4$\\
2021gtr & CSM & $5.82_{-2.67}^{+9.23}$ & $51.70_{-0.24}^{+0.32}$ & $0.06_{-0.06}^{+0.73}$ & $0.205_{-0.150}^{+0.244}$ & $43.9$ & MN & $17.0$\\
2021hpc & CSM & $11.02_{-5.46}^{+11.04}$ & $52.33_{-0.24}^{+0.30}$ & $0.30_{-0.28}^{+0.73}$ & $0.161_{-0.099}^{+0.163}$ & $60.4$ & MN & $5.6$\\
2021hpx & MN & $3.21_{-0.35}^{+0.62}$ & $50.53_{-0.68}^{+0.54}$ & $0.02_{-0.02}^{+0.33}$ & $0.137_{-0.090}^{+0.121}$ & $2.0$ & CSM & $15.6$\\
2021kty & CSM & $8.33_{-1.56}^{+1.78}$ & $51.26_{-0.13}^{+0.12}$ & $3.24_{-0.39}^{+0.55}$ & $0.138_{-0.094}^{+0.117}$ & $13.5$ & MN & $51.5$\\
2021mkr & MN & $4.61_{-0.54}^{+0.83}$ & $50.23_{-0.79}^{+0.56}$ & $0.03_{-0.03}^{+0.56}$ & $0.889_{-0.092}^{+0.098}$ & $5.5$ & CSM & $14.1$\\
2021nxq & MN & $3.16_{-0.69}^{+1.11}$ & $50.16_{-0.58}^{+0.75}$ & $0.02_{-0.02}^{+0.26}$ & $0.657_{-0.325}^{+0.226}$ & $7.4$ & CSM & $4.1$\\
2021vuw & MN & $5.49_{-1.04}^{+1.03}$ & $50.22_{-0.85}^{+0.79}$ & $0.03_{-0.03}^{+0.27}$ & $0.255_{-0.179}^{+0.255}$ & $2.8$ & CSM & $5.6$\\
2021xfu & CSM & $25.70_{-5.18}^{+3.04}$ & $51.74_{-0.14}^{+0.16}$ & $0.17_{-0.15}^{+2.38}$ & $0.173_{-0.125}^{+0.232}$ & $5.5$ & MN & $422.5$\\
2021ynn & CSM & $15.52_{-5.29}^{+6.40}$ & $52.05_{-0.31}^{+0.31}$ & $4.28_{-2.01}^{+2.09}$ & $0.356_{-0.247}^{+0.351}$ & $0.7$ & MN & $0.6$\\
2021yrp & CSM & $23.03_{-5.60}^{+4.36}$ & $51.87_{-0.20}^{+0.24}$ & $4.22_{-0.99}^{+1.13}$ & $0.245_{-0.150}^{+0.193}$ & $7.0$ & MN & $22.2$\\
2021zcl & CSM & $23.29_{-2.33}^{+2.43}$ & $51.59_{-0.11}^{+0.10}$ & $0.27_{-0.22}^{+0.69}$ & $0.554_{-0.079}^{+0.091}$ & $9.9$ & MN & $2.5$\\
2022ful & CSM & $21.34_{-6.89}^{+5.08}$ & $52.04_{-0.19}^{+0.17}$ & $3.33_{-3.21}^{+2.46}$ & $0.540_{-0.357}^{+0.458}$ & $1.7$ & MN & $13.8$\\
2022le & CSM & $15.42_{-4.41}^{+6.92}$ & $52.34_{-0.15}^{+0.15}$ & $0.07_{-0.06}^{+0.40}$ & $0.115_{-0.082}^{+0.105}$ & $10.7$ & MN & $479.2$\\
2022ljr & MN & $1.98_{-0.58}^{+0.98}$ & $51.57_{-0.35}^{+0.42}$ & $0.02_{-0.02}^{+0.25}$ & $0.187_{-0.133}^{+0.207}$ & $5.7$ & A & $19.6$\\
2022lxd & MN & $3.28_{-0.87}^{+2.01}$ & $51.08_{-1.28}^{+0.70}$ & $0.02_{-0.02}^{+0.37}$ & $0.155_{-0.113}^{+0.187}$ & $6.8$ & CSM & $6.3$\\
2022npq & MN & $2.78_{-0.29}^{+0.54}$ & $49.93_{-0.59}^{+0.66}$ & $0.01_{-0.01}^{+0.23}$ & $0.183_{-0.125}^{+0.168}$ & $8.8$ & CSM & $-0.5$\\
2022pjq & CSM & $16.32_{-7.43}^{+7.55}$ & $51.61_{-0.25}^{+0.28}$ & $0.60_{-0.56}^{+1.80}$ & $0.363_{-0.227}^{+0.262}$ & $3.1$ & MN & $8.9$\\
2022ued & CSM & $21.29_{-6.72}^{+5.70}$ & $51.40_{-0.20}^{+0.20}$ & $2.82_{-0.55}^{+0.74}$ & $0.198_{-0.132}^{+0.184}$ & $16.5$ & MN & $25.0$\\
DES14S2qri & CSM & $9.14_{-5.15}^{+7.80}$ & $51.91_{-0.36}^{+0.33}$ & $0.08_{-0.08}^{+0.78}$ & $0.116_{-0.083}^{+0.124}$ & $17.0$ & MN & $3.6$\\
DES14X2byo & MN & $3.08_{-0.47}^{+0.58}$ & $51.93_{-0.16}^{+0.15}$ & $0.09_{-0.09}^{+0.86}$ & $0.088_{-0.062}^{+0.095}$ & $17.6$ & CSM & $17.5$\\
DES14X3taz & CSM & $19.07_{-5.24}^{+5.77}$ & $52.27_{-0.17}^{+0.17}$ & $6.16_{-1.70}^{+1.88}$ & $0.212_{-0.143}^{+0.198}$ & $1.4$ & MN & $13.5$\\
DES15E2mlf & MN & $3.92_{-0.92}^{+1.18}$ & $51.94_{-0.31}^{+0.29}$ & $0.04_{-0.03}^{+0.73}$ & $0.016_{-0.012}^{+0.022}$ & $1.8$ & CSM & $-6.7$\\
DES15X1noe & MN & $3.43_{-0.28}^{+0.35}$ & $49.75_{-0.52}^{+0.64}$ & $0.03_{-0.03}^{+0.52}$ & $0.112_{-0.058}^{+0.068}$ & $1.3$ & CSM & $4.8$\\
DES15X3hm & CSM & $15.87_{-6.40}^{+7.50}$ & $52.56_{-0.19}^{+0.19}$ & $0.05_{-0.05}^{+0.51}$ & $0.082_{-0.058}^{+0.089}$ & $0.4$ & MN & $4.0$\\
DES16C2aix & CSM & $20.12_{-8.16}^{+6.36}$ & $52.36_{-0.33}^{+0.24}$ & $0.36_{-0.33}^{+3.20}$ & $0.836_{-0.524}^{+0.601}$ & $9.2$ & MN & $-6.8$\\
DES16C3dmp & CSM & $12.24_{-2.44}^{+4.16}$ & $51.94_{-0.14}^{+0.15}$ & $3.81_{-2.29}^{+1.11}$ & $0.075_{-0.052}^{+0.076}$ & $98.5$ & MN & $141.8$\\
DES17X1amf & CSM & $14.78_{-9.33}^{+6.48}$ & $52.68_{-0.30}^{+0.19}$ & $0.08_{-0.07}^{+0.73}$ & $0.802_{-0.203}^{+0.168}$ & $18.2$ & MN & $68.8$\\
DES17X1blv & MN & $1.29_{-0.23}^{+0.58}$ & $50.63_{-0.36}^{+0.46}$ & $0.04_{-0.04}^{+0.48}$ & $0.784_{-0.280}^{+0.221}$ & $1.8$ & CSM & $2.5$\\
iPTF13ajg & CSM & $13.22_{-3.43}^{+5.19}$ & $52.39_{-0.17}^{+0.17}$ & $0.15_{-0.14}^{+2.64}$ & $0.801_{-0.198}^{+0.177}$ & $21.4$ & MN & $-1.1$\\
iPTF13ehe & MN & $6.48_{-1.06}^{+1.48}$ & $50.41_{-0.92}^{+0.65}$ & $0.18_{-0.18}^{+2.14}$ & $0.552_{-0.328}^{+0.338}$ & $8.0$ & CSM & $4.6$\\
iPTF15eov & CSM & $19.05_{-5.15}^{+5.70}$ & $52.48_{-0.13}^{+0.14}$ & $0.27_{-0.22}^{+4.20}$ & $0.040_{-0.029}^{+0.057}$ & $234.4$ & MN & $386.2$\\
iPTF16eh & CSM & $8.80_{-2.56}^{+2.67}$ & $52.68_{-0.18}^{+0.18}$ & $0.06_{-0.06}^{+0.91}$ & $1.212_{-0.179}^{+0.183}$ & $5.6$ & MN & $84.2$\\
LSQ12dlf & MN & $1.04_{-0.03}^{+0.06}$ & $49.86_{-0.48}^{+0.33}$ & $0.04_{-0.04}^{+0.37}$ & $0.029_{-0.022}^{+0.036}$ & $2.4$ & CSM & $12.0$\\
LSQ14bdq & CSM & $23.86_{-5.11}^{+3.57}$ & $51.86_{-0.08}^{+0.13}$ & $0.08_{-0.07}^{+0.51}$ & $0.187_{-0.109}^{+0.144}$ & $8.4$ & MN & $7.8$\\
LSQ14mo & MN & $1.54_{-0.30}^{+0.42}$ & $51.11_{-0.24}^{+0.25}$ & $0.00_{-0.00}^{+0.06}$ & $0.154_{-0.104}^{+0.153}$ & $7.9$ & CSM & $3.6$\\
OGLE15qz & MN & $4.93_{-0.51}^{+0.77}$ & $50.39_{-0.75}^{+0.51}$ & $0.03_{-0.03}^{+0.60}$ & $0.197_{-0.118}^{+0.149}$ & $6.6$ & CSM & $16.8$\\
PS110awh & MN & $4.19_{-1.28}^{+1.56}$ & $51.94_{-0.39}^{+0.34}$ & $0.05_{-0.05}^{+0.73}$ & $0.103_{-0.072}^{+0.104}$ & $10.7$ & CSM & $6.2$\\
PS110ky & MN & $1.82_{-0.51}^{+0.84}$ & $51.40_{-0.37}^{+0.37}$ & $0.01_{-0.01}^{+0.24}$ & $0.103_{-0.070}^{+0.089}$ & $5.7$ & CSM & $9.4$\\
PS110pm & MN & $3.22_{-1.06}^{+2.99}$ & $51.07_{-1.26}^{+0.76}$ & $0.03_{-0.03}^{+0.49}$ & $0.094_{-0.067}^{+0.116}$ & $8.5$ & CSM & $-0.1$\\
PS111aib & MN & $7.83_{-1.31}^{+2.66}$ & $50.52_{-0.80}^{+0.63}$ & $0.06_{-0.05}^{+0.68}$ & $0.212_{-0.087}^{+0.103}$ & $5.7$ & CSM & $37.3$\\
PS111ap & CSM & $5.96_{-1.89}^{+2.03}$ & $51.93_{-0.14}^{+0.16}$ & $0.05_{-0.05}^{+0.87}$ & $0.207_{-0.147}^{+0.219}$ & $1.7$ & MN & $27.2$\\
PS112bqf & CSM & $15.99_{-4.31}^{+6.15}$ & $51.84_{-0.20}^{+0.19}$ & $5.67_{-3.13}^{+1.58}$ & $0.168_{-0.112}^{+0.166}$ & $1.4$ & MN & $3.7$\\
PS112cil & MN & $1.25_{-0.18}^{+0.27}$ & $50.80_{-0.19}^{+0.24}$ & $0.00_{-0.00}^{+0.08}$ & $0.116_{-0.082}^{+0.126}$ & $7.0$ & CSM & $12.6$\\
PS113or & MN & $6.81_{-2.41}^{+2.47}$ & $51.89_{-0.52}^{+0.33}$ & $0.04_{-0.04}^{+0.76}$ & $0.029_{-0.021}^{+0.042}$ & $8.8$ & CSM & $-3.6$\\
PS114bj & MN & $23.83_{-4.11}^{+3.63}$ & $51.85_{-0.21}^{+0.15}$ & $0.10_{-0.09}^{+0.75}$ & $0.470_{-0.285}^{+0.307}$ & $8.0$ & CSM & $195.3$\\
PS15cjz & MN & $4.89_{-0.42}^{+0.46}$ & $50.00_{-0.53}^{+0.64}$ & $0.01_{-0.01}^{+0.05}$ & $0.877_{-0.138}^{+0.152}$ & $28.7$ & CSM & $75.6$\\
PTF09atu & MN & $5.21_{-1.02}^{+1.54}$ & $50.12_{-0.69}^{+0.83}$ & $0.06_{-0.06}^{+0.75}$ & $0.573_{-0.260}^{+0.250}$ & $5.7$ & CSM & $3.9$\\
PTF09cnd & MN & $5.26_{-1.20}^{+1.27}$ & $51.53_{-0.33}^{+0.24}$ & $0.03_{-0.03}^{+0.46}$ & $0.034_{-0.025}^{+0.045}$ & $20.4$ & CSM & $40.1$\\
PTF12dam & CSM & $28.34_{-1.46}^{+1.16}$ & $52.01_{-0.05}^{+0.04}$ & $9.19_{-0.49}^{+0.60}$ & $0.074_{-0.047}^{+0.060}$ & $503.7$ & MN & $533.9$\\
PTF12mxx & MN & $3.26_{-0.72}^{+2.22}$ & $50.84_{-1.30}^{+0.92}$ & $0.02_{-0.02}^{+0.53}$ & $0.573_{-0.251}^{+0.238}$ & $6.6$ & CSM & $0.4$\\
SNLS06D4eu & MN & $3.20_{-1.14}^{+1.48}$ & $51.87_{-0.49}^{+0.41}$ & $0.04_{-0.04}^{+0.55}$ & $0.126_{-0.073}^{+0.090}$ & $10.3$ & CSM & $13.9$\\
SNLS07D2bv & CSM & $13.75_{-6.03}^{+8.45}$ & $52.28_{-0.22}^{+0.17}$ & $0.49_{-0.48}^{+5.48}$ & $0.113_{-0.076}^{+0.091}$ & $3.8$ & MN & $14.7$\\
\end{longtable}\endgroup

\begingroup
\fontsize{8.5}{10}\selectfont
\setlength{\tabcolsep}{3pt}
\setlength{\LTcapwidth}{\textwidth}
\renewcommand{\arraystretch}{1.3}
\begin{longtable}{@{}llrrrrrrr@{}}
\caption{Model-specific parameters and log evidence for the same preferred fits as Table~\ref{tab:current-campaign}. Values are posterior medians with central 68 per cent intervals. Luminosity is in erg s$^{-1}$, spin-down time in seconds, masses in $\Msun$ and radius in cm. CSM masses are spherical-equivalent; $M_{\rm swept}$ is the mass reached by the final observation and $M_{\rm CSM}$ is the total profile mass. Dashes denote parameters absent from the selected model.}\label{tab:model-specific-catalogue}\\
\toprule
Object & Model & $\log_{10} L_0$ & $\log_{10}\tau_{\rm sd}$ & $n$ & $M_{\rm swept}$ & $M_{\rm CSM}$ & $\log_{10} r_{\rm in}$ & $\ln Z$\\\midrule
\endfirsthead
\multicolumn{9}{l}{Table~\ref{tab:model-specific-catalogue} continued.}\\
\toprule
Object & Model & $\log_{10} L_0$ & $\log_{10}\tau_{\rm sd}$ & $n$ & $M_{\rm swept}$ & $M_{\rm CSM}$ & $\log_{10} r_{\rm in}$ & $\ln Z$\\\midrule
\endhead
\bottomrule\endfoot
2007bi & CSM & -- & -- & -- & $21.52_{-5.13}^{+9.78}$ & $21.52_{-5.13}^{+9.96}$ & $15.01_{-0.23}^{+0.15}$ & $389.9$\\
2010gx & MN & $44.81_{-0.03}^{+0.05}$ & $7.06_{-0.13}^{+0.18}$ & $3.67_{-1.29}^{+1.98}$ & -- & -- & -- & $839.9$\\
2010hy & CSM & -- & -- & -- & $8.22_{-2.37}^{+3.12}$ & $8.22_{-2.37}^{+3.12}$ & $14.51_{-0.57}^{+0.65}$ & $96.9$\\
2010kd & CSM & -- & -- & -- & $5.57_{-0.55}^{+0.66}$ & $6.04_{-0.68}^{+0.93}$ & $15.83_{-0.04}^{+0.04}$ & $168.9$\\
2010md & CSM & -- & -- & -- & $1.94_{-0.38}^{+0.55}$ & $2.02_{-0.41}^{+0.75}$ & $15.63_{-0.06}^{+0.06}$ & $485.1$\\
2011ke & CSM & -- & -- & -- & $2.26_{-0.26}^{+0.27}$ & $19.84_{-17.42}^{+15.32}$ & $15.32_{-0.03}^{+0.04}$ & $564.6$\\
2011kg & MN & $44.14_{-0.04}^{+0.04}$ & $7.76_{-0.16}^{+0.12}$ & $5.70_{-1.26}^{+1.27}$ & -- & -- & -- & $507.1$\\
2012il & CSM & -- & -- & -- & $3.17_{-0.95}^{+0.96}$ & $3.82_{-1.23}^{+5.83}$ & $15.35_{-0.12}^{+0.10}$ & $153.3$\\
2013dg & MN & $44.78_{-0.11}^{+0.15}$ & $6.85_{-0.25}^{+0.34}$ & $3.86_{-1.77}^{+2.35}$ & -- & -- & -- & $291.5$\\
2015bn & CSM & -- & -- & -- & $13.51_{-0.69}^{+1.50}$ & $13.76_{-0.78}^{+2.31}$ & $15.63_{-0.02}^{+0.03}$ & $1140.7$\\
2016ard & CSM & -- & -- & -- & $1.69_{-0.38}^{+0.59}$ & $2.19_{-0.62}^{+1.61}$ & $15.58_{-0.04}^{+0.05}$ & $513.7$\\
2016eay & CSM & -- & -- & -- & $0.74_{-0.17}^{+0.23}$ & $0.74_{-0.17}^{+0.23}$ & $14.83_{-0.08}^{+0.15}$ & $316.4$\\
2016inl & MN & $44.73_{-0.09}^{+0.16}$ & $7.13_{-0.19}^{+0.23}$ & $5.65_{-1.91}^{+1.56}$ & -- & -- & -- & $181.4$\\
2017dwh & MN & $45.06_{-0.38}^{+0.29}$ & $6.87_{-0.30}^{+0.32}$ & $3.17_{-1.15}^{+2.21}$ & -- & -- & -- & $166.0$\\
2017egm & CSM & -- & -- & -- & $0.35_{-0.12}^{+0.22}$ & $0.35_{-0.12}^{+0.22}$ & $13.58_{-0.06}^{+0.09}$ & $-32.4$\\
2017ens & CSM & -- & -- & -- & $0.77_{-0.14}^{+0.15}$ & $11.96_{-8.98}^{+63.27}$ & $15.38_{-0.03}^{+0.03}$ & $667.1$\\
2017gci & CSM & -- & -- & -- & $7.63_{-0.09}^{+0.21}$ & $7.63_{-0.09}^{+0.21}$ & $15.14_{-0.01}^{+0.01}$ & $-74.4$\\
2018avk & CSM & -- & -- & -- & $0.11_{-0.02}^{+0.02}$ & $0.17_{-0.05}^{+0.36}$ & $16.41_{-0.04}^{+0.04}$ & $733.4$\\
2018bgv & CSM & -- & -- & -- & $0.76_{-0.13}^{+0.12}$ & $0.85_{-0.12}^{+0.18}$ & $15.37_{-0.03}^{+0.03}$ & $608.4$\\
2018bsz & CSM & -- & -- & -- & $5.08_{-0.47}^{+0.49}$ & $5.08_{-0.47}^{+0.49}$ & $15.28_{-0.03}^{+0.03}$ & $-711.7$\\
2018bym & CSM & -- & -- & -- & $3.46_{-0.54}^{+0.67}$ & $3.62_{-0.57}^{+0.73}$ & $15.89_{-0.05}^{+0.05}$ & $2558.3$\\
2018cxa & CSM & -- & -- & -- & $0.47_{-0.12}^{+0.14}$ & $0.48_{-0.12}^{+0.15}$ & $14.89_{-0.20}^{+0.22}$ & $186.0$\\
2018ffj & CSM & -- & -- & -- & $35.59_{-5.63}^{+7.33}$ & $35.92_{-5.65}^{+7.26}$ & $15.85_{-0.08}^{+0.09}$ & $858.5$\\
2018ffs & MN & $44.61_{-0.19}^{+0.16}$ & $7.09_{-0.22}^{+0.31}$ & $3.87_{-1.72}^{+2.56}$ & -- & -- & -- & $404.0$\\
2018gft & CSM & -- & -- & -- & $9.82_{-1.33}^{+72.54}$ & $9.98_{-1.40}^{+73.20}$ & $15.68_{-0.05}^{+0.05}$ & $1043.6$\\
2018hpq & CSM & -- & -- & -- & $0.32_{-0.12}^{+0.15}$ & $1.06_{-0.58}^{+1.28}$ & $15.77_{-0.08}^{+0.07}$ & $245.0$\\
2018hti & CSM & -- & -- & -- & $2.77_{-0.10}^{+0.11}$ & $2.79_{-0.10}^{+0.11}$ & $15.77_{-0.01}^{+0.01}$ & $-3106.1$\\
2018ibb & MN & $44.85_{-0.04}^{+0.05}$ & $7.97_{-0.04}^{+0.02}$ & $6.92_{-1.12}^{+0.69}$ & -- & -- & -- & $818.0$\\
2018kyt & CSM & -- & -- & -- & $2.37_{-0.39}^{+0.69}$ & $2.37_{-0.39}^{+0.71}$ & $15.31_{-0.22}^{+0.05}$ & $1288.1$\\
2018lfd & MN & $45.00_{-0.08}^{+0.09}$ & $7.18_{-0.24}^{+0.33}$ & $4.06_{-1.84}^{+2.43}$ & -- & -- & -- & $208.5$\\
2018lfe & MN & $44.85_{-0.09}^{+0.13}$ & $7.47_{-0.37}^{+0.35}$ & $4.44_{-2.16}^{+2.29}$ & -- & -- & -- & $210.3$\\
2018lzv & CSM & -- & -- & -- & $63.98_{-12.03}^{+13.69}$ & $66.73_{-11.35}^{+13.82}$ & $15.54_{-0.11}^{+0.11}$ & $158.4$\\
2018lzx & CSM & -- & -- & -- & $176.87_{-16.84}^{+18.73}$ & $177.67_{-16.68}^{+18.95}$ & $15.65_{-0.06}^{+0.06}$ & $495.8$\\
2019aamp & MN & $45.44_{-0.23}^{+0.18}$ & $7.51_{-0.43}^{+0.30}$ & $4.61_{-2.09}^{+2.05}$ & -- & -- & -- & $325.7$\\
2019aamq & MN & $45.03_{-0.23}^{+0.28}$ & $7.71_{-0.35}^{+0.20}$ & $4.54_{-1.85}^{+2.17}$ & -- & -- & -- & $287.7$\\
2019aamr & MN & $44.75_{-0.10}^{+0.15}$ & $7.71_{-0.42}^{+0.21}$ & $5.11_{-2.27}^{+1.95}$ & -- & -- & -- & $272.7$\\
2019aams & MN & $45.09_{-0.10}^{+0.14}$ & $7.69_{-0.43}^{+0.23}$ & $4.86_{-2.16}^{+2.17}$ & -- & -- & -- & $165.7$\\
2019aamt & CSM & -- & -- & -- & $10.75_{-3.63}^{+4.45}$ & $10.91_{-3.61}^{+4.42}$ & $14.98_{-0.28}^{+0.19}$ & $300.1$\\
2019aamu & MN & $44.62_{-0.31}^{+0.33}$ & $7.63_{-0.43}^{+0.25}$ & $4.60_{-2.11}^{+2.27}$ & -- & -- & -- & $134.0$\\
2019aamv & CSM & -- & -- & -- & $122.42_{-13.16}^{+14.60}$ & $122.42_{-13.16}^{+14.59}$ & $14.31_{-0.32}^{+0.33}$ & $834.8$\\
2019aamx & MN & $44.73_{-0.16}^{+0.20}$ & $7.54_{-0.42}^{+0.34}$ & $4.35_{-2.04}^{+2.40}$ & -- & -- & -- & $201.6$\\
2019bgu & MN & $44.60_{-0.17}^{+0.20}$ & $6.62_{-0.28}^{+0.32}$ & $2.65_{-0.85}^{+1.74}$ & -- & -- & -- & $204.8$\\
2019cca & MN & $45.09_{-0.13}^{+0.35}$ & $7.67_{-0.76}^{+0.20}$ & $4.17_{-1.68}^{+1.65}$ & -- & -- & -- & $151.1$\\
2019cdt & CSM & -- & -- & -- & $0.10_{-0.05}^{+0.10}$ & $0.29_{-0.18}^{+7.06}$ & $15.38_{-0.14}^{+0.12}$ & $276.7$\\
2019cwu & MN & $44.79_{-0.19}^{+0.18}$ & $7.74_{-0.28}^{+0.19}$ & $4.53_{-1.92}^{+2.28}$ & -- & -- & -- & $438.8$\\
2019dgr & MN & $45.03_{-0.16}^{+0.67}$ & $7.44_{-1.14}^{+0.39}$ & $3.51_{-1.16}^{+2.10}$ & -- & -- & -- & $192.5$\\
2019dlr & MN & $44.82_{-0.23}^{+0.21}$ & $7.70_{-0.30}^{+0.21}$ & $4.21_{-1.81}^{+2.25}$ & -- & -- & -- & $166.6$\\
2019enz & MN & $45.07_{-0.11}^{+0.13}$ & $7.45_{-0.50}^{+0.40}$ & $4.36_{-2.18}^{+2.41}$ & -- & -- & -- & $109.2$\\
2019eot & CSM & -- & -- & -- & $1.46_{-0.23}^{+0.22}$ & $1.47_{-0.23}^{+0.22}$ & $15.95_{-0.03}^{+0.03}$ & $1601.2$\\
2019gfm & CSM & -- & -- & -- & $11.17_{-1.88}^{+2.31}$ & $11.41_{-1.91}^{+2.42}$ & $15.21_{-0.13}^{+0.12}$ & $311.3$\\
2019gqi & MN & $44.75_{-0.11}^{+0.13}$ & $7.76_{-0.39}^{+0.16}$ & $5.08_{-1.92}^{+1.90}$ & -- & -- & -- & $209.8$\\
2019hno & CSM & -- & -- & -- & $0.81_{-0.23}^{+0.30}$ & $0.84_{-0.26}^{+0.39}$ & $15.06_{-0.13}^{+0.20}$ & $566.0$\\
2019kcy & MN & $45.10_{-0.12}^{+0.17}$ & $7.71_{-0.44}^{+0.20}$ & $4.67_{-2.20}^{+1.96}$ & -- & -- & -- & $207.2$\\
2019kwq & CSM & -- & -- & -- & $142.47_{-42.73}^{+19.39}$ & $142.47_{-42.72}^{+19.39}$ & $15.42_{-0.12}^{+0.10}$ & $500.3$\\
2019kws & CSM & -- & -- & -- & $0.42_{-0.19}^{+0.28}$ & $0.46_{-0.22}^{+0.40}$ & $14.97_{-0.39}^{+0.28}$ & $983.4$\\
2019kwt & CSM & -- & -- & -- & $6.36_{-1.73}^{+1.90}$ & $7.77_{-1.90}^{+2.61}$ & $15.80_{-0.16}^{+0.10}$ & $1094.9$\\
2019kwu & MN & $45.06_{-0.07}^{+0.09}$ & $7.74_{-0.34}^{+0.19}$ & $4.75_{-2.12}^{+2.16}$ & -- & -- & -- & $377.5$\\
2019lsq & CSM & -- & -- & -- & $60.16_{-4.65}^{+4.89}$ & $60.16_{-4.65}^{+4.89}$ & $15.27_{-0.04}^{+0.04}$ & $1718.4$\\
2019neq & CSM & -- & -- & -- & $19.47_{-1.15}^{+1.20}$ & $19.49_{-1.14}^{+1.21}$ & $15.29_{-0.03}^{+0.03}$ & $1332.2$\\
2019nhs & MN & $45.06_{-0.10}^{+0.10}$ & $6.53_{-0.29}^{+0.30}$ & $2.69_{-0.82}^{+1.33}$ & -- & -- & -- & $810.4$\\
2019otl & MN & $45.37_{-0.19}^{+0.22}$ & $7.27_{-0.35}^{+0.37}$ & $3.53_{-1.51}^{+2.24}$ & -- & -- & -- & $215.7$\\
2019pud & CSM & -- & -- & -- & $1.55_{-0.92}^{+1.89}$ & $1.61_{-0.97}^{+2.03}$ & $14.80_{-0.26}^{+0.30}$ & $134.5$\\
2019sgg & MN & $45.21_{-0.16}^{+0.19}$ & $7.14_{-0.43}^{+0.53}$ & $4.02_{-2.16}^{+2.66}$ & -- & -- & -- & $420.3$\\
2019sgh & CSM & -- & -- & -- & $2.28_{-0.61}^{+1.09}$ & $2.31_{-0.60}^{+1.07}$ & $15.40_{-1.09}^{+0.20}$ & $455.0$\\
2019szu & CSM & -- & -- & -- & $6.91_{-1.18}^{+1.69}$ & $16.67_{-5.31}^{+14.05}$ & $14.95_{-0.18}^{+0.15}$ & $662.9$\\
2019ujb & CSM & -- & -- & -- & $0.90_{-0.35}^{+2.34}$ & $1.31_{-0.66}^{+2.99}$ & $15.56_{-0.09}^{+0.31}$ & $1083.5$\\
2019vvc & MN & $45.00_{-0.06}^{+0.09}$ & $7.74_{-0.24}^{+0.18}$ & $5.22_{-2.29}^{+1.90}$ & -- & -- & -- & $216.6$\\
2019xaq & CSM & -- & -- & -- & $2.58_{-0.76}^{+1.51}$ & $2.85_{-0.87}^{+4.64}$ & $15.45_{-0.12}^{+0.08}$ & $273.4$\\
2019xdy & MN & $44.43_{-0.13}^{+0.13}$ & $7.25_{-0.26}^{+0.31}$ & $4.41_{-2.01}^{+2.30}$ & -- & -- & -- & $354.3$\\
2019zbv & MN & $45.20_{-0.17}^{+0.13}$ & $7.81_{-0.21}^{+0.13}$ & $4.94_{-1.95}^{+2.12}$ & -- & -- & -- & $1667.8$\\
2019zeu & MN & $44.90_{-0.08}^{+0.09}$ & $7.83_{-0.24}^{+0.13}$ & $5.20_{-2.07}^{+1.93}$ & -- & -- & -- & $538.5$\\
2020abjc & CSM & -- & -- & -- & $11.21_{-4.56}^{+6.30}$ & $11.68_{-4.73}^{+6.56}$ & $15.82_{-0.16}^{+0.15}$ & $1200.1$\\
2020adkm & MN & $45.15_{-0.18}^{+0.18}$ & $7.52_{-0.42}^{+0.30}$ & $3.44_{-1.53}^{+2.87}$ & -- & -- & -- & $275.8$\\
2020afag & CSM & -- & -- & -- & $50.73_{-6.79}^{+8.66}$ & $50.73_{-6.78}^{+8.68}$ & $15.05_{-0.05}^{+0.06}$ & $1157.8$\\
2020afah & CSM & -- & -- & -- & $2.23_{-0.37}^{+0.61}$ & $3.23_{-0.78}^{+2.54}$ & $15.25_{-0.17}^{+0.11}$ & $596.3$\\
2020ank & CSM & -- & -- & -- & $0.98_{-0.23}^{+0.43}$ & $1.00_{-0.23}^{+0.44}$ & $15.97_{-0.07}^{+0.07}$ & $130.4$\\
2020aup & CSM & -- & -- & -- & $11.35_{-6.98}^{+16.42}$ & $13.11_{-7.40}^{+16.08}$ & $15.33_{-0.24}^{+0.19}$ & $190.0$\\
2020auv & CSM & -- & -- & -- & $1.66_{-0.74}^{+2.23}$ & $1.66_{-0.74}^{+2.23}$ & $15.27_{-0.15}^{+0.11}$ & $425.9$\\
2020dlb & MN & $45.39_{-0.07}^{+0.06}$ & $7.12_{-0.25}^{+0.30}$ & $3.26_{-1.43}^{+2.73}$ & -- & -- & -- & $411.7$\\
2020exj & CSM & -- & -- & -- & $0.29_{-0.12}^{+0.29}$ & $0.33_{-0.15}^{+0.51}$ & $15.62_{-0.08}^{+0.07}$ & $590.8$\\
2020fvm & CSM & -- & -- & -- & $53.05_{-5.28}^{+6.61}$ & $53.05_{-5.28}^{+6.61}$ & $13.85_{-0.12}^{+0.13}$ & $1988.7$\\
2020htd & CSM & -- & -- & -- & $1.98_{-0.38}^{+1.10}$ & $2.84_{-0.62}^{+1.80}$ & $14.26_{-0.31}^{+0.39}$ & $1009.8$\\
2020iyj & MN & $44.85_{-0.13}^{+0.18}$ & $7.85_{-0.17}^{+0.10}$ & $5.43_{-1.93}^{+1.77}$ & -- & -- & -- & $430.9$\\
2020jii & MN & $44.91_{-0.07}^{+0.10}$ & $7.51_{-0.36}^{+0.29}$ & $4.38_{-1.97}^{+2.34}$ & -- & -- & -- & $281.9$\\
2020kox & CSM & -- & -- & -- & $94.90_{-9.87}^{+13.33}$ & $94.99_{-9.76}^{+13.32}$ & $15.32_{-0.08}^{+0.11}$ & $341.8$\\
2020qef & CSM & -- & -- & -- & $0.63_{-0.20}^{+0.32}$ & $0.78_{-0.26}^{+0.39}$ & $15.11_{-0.20}^{+0.15}$ & $537.5$\\
2020qlb & CSM & -- & -- & -- & $8.74_{-0.29}^{+0.25}$ & $397.58_{-49.33}^{+63.10}$ & $15.91_{-0.02}^{+0.02}$ & $1104.8$\\
2020rmv & CSM & -- & -- & -- & $8.21_{-2.06}^{+2.57}$ & $9.27_{-2.26}^{+2.78}$ & $15.93_{-0.05}^{+0.05}$ & $864.8$\\
2020tcw & CSM & -- & -- & -- & $7.59_{-1.30}^{+1.36}$ & $7.59_{-1.30}^{+1.36}$ & $15.26_{-0.05}^{+0.05}$ & $244.5$\\
2020uew & CSM & -- & -- & -- & $10.08_{-2.30}^{+3.23}$ & $10.95_{-2.65}^{+4.56}$ & $15.05_{-0.26}^{+0.18}$ & $313.6$\\
2020vpg & MN & $43.49_{-0.25}^{+0.30}$ & $7.65_{-0.62}^{+0.26}$ & $4.35_{-1.99}^{+2.33}$ & -- & -- & -- & $351.8$\\
2020wnt & CSM & -- & -- & -- & $1.26_{-0.08}^{+0.06}$ & $1.27_{-0.08}^{+0.07}$ & $15.72_{-0.03}^{+0.03}$ & $158.0$\\
2020xga & CSM & -- & -- & -- & $7.09_{-3.72}^{+7.04}$ & $9.39_{-5.00}^{+10.56}$ & $15.46_{-0.48}^{+0.35}$ & $276.4$\\
2020xgd & MN & $44.93_{-0.09}^{+0.12}$ & $7.43_{-0.42}^{+0.40}$ & $3.79_{-1.67}^{+2.57}$ & -- & -- & -- & $376.8$\\
2020xkv & CSM & -- & -- & -- & $8.59_{-3.08}^{+5.48}$ & $9.07_{-3.32}^{+5.52}$ & $15.18_{-0.08}^{+0.08}$ & $1903.6$\\
2020znr & CSM & -- & -- & -- & $165.85_{-31.75}^{+19.89}$ & $172.39_{-23.65}^{+24.94}$ & $15.60_{-0.13}^{+0.08}$ & $1783.3$\\
2020zzb & MN & $44.23_{-0.21}^{+0.23}$ & $7.39_{-0.34}^{+0.34}$ & $3.29_{-1.34}^{+2.22}$ & -- & -- & -- & $345.6$\\
2021bnw & CSM & -- & -- & -- & $31.08_{-2.16}^{+3.13}$ & $31.08_{-2.16}^{+3.13}$ & $15.17_{-0.05}^{+0.06}$ & $778.8$\\
2021een & CSM & -- & -- & -- & $6.88_{-2.42}^{+3.08}$ & $6.90_{-2.43}^{+3.14}$ & $15.19_{-0.18}^{+0.18}$ & $204.5$\\
2021ejo & MN & $45.06_{-0.24}^{+0.30}$ & $7.79_{-0.29}^{+0.15}$ & $5.71_{-2.25}^{+1.48}$ & -- & -- & -- & $318.2$\\
2021ek & CSM & -- & -- & -- & $0.98_{-0.24}^{+0.44}$ & $1.17_{-0.32}^{+0.68}$ & $14.80_{-0.15}^{+0.15}$ & $485.1$\\
2021fpl & CSM & -- & -- & -- & $3.53_{-1.34}^{+1.05}$ & $3.59_{-1.35}^{+1.07}$ & $15.42_{-0.13}^{+0.14}$ & $494.9$\\
2021gtr & CSM & -- & -- & -- & $18.16_{-7.50}^{+9.74}$ & $28.48_{-11.67}^{+21.86}$ & $16.15_{-0.40}^{+0.18}$ & $410.2$\\
2021hpc & CSM & -- & -- & -- & $599.49_{-271.35}^{+414.36}$ & $3736.54_{-2516.69}^{+9550.89}$ & $14.76_{-0.42}^{+0.46}$ & $819.7$\\
2021hpx & MN & $45.25_{-0.12}^{+0.13}$ & $6.63_{-0.27}^{+0.28}$ & $2.87_{-0.83}^{+1.42}$ & -- & -- & -- & $375.3$\\
2021kty & CSM & -- & -- & -- & $1.08_{-0.24}^{+0.33}$ & $1.08_{-0.24}^{+0.34}$ & $14.83_{-0.11}^{+0.11}$ & $280.9$\\
2021mkr & MN & $45.27_{-0.09}^{+0.12}$ & $7.63_{-0.31}^{+0.24}$ & $4.47_{-1.89}^{+2.25}$ & -- & -- & -- & $289.5$\\
2021nxq & MN & $44.57_{-0.33}^{+0.29}$ & $7.39_{-0.54}^{+0.38}$ & $4.15_{-1.88}^{+2.49}$ & -- & -- & -- & $303.6$\\
2021vuw & MN & $45.25_{-0.22}^{+0.25}$ & $6.81_{-0.31}^{+0.24}$ & $1.94_{-0.31}^{+0.65}$ & -- & -- & -- & $374.0$\\
2021xfu & CSM & -- & -- & -- & $97.72_{-16.98}^{+19.53}$ & $98.42_{-16.85}^{+19.36}$ & $15.51_{-0.07}^{+0.07}$ & $697.1$\\
2021ynn & CSM & -- & -- & -- & $0.46_{-0.26}^{+0.63}$ & $0.49_{-0.27}^{+0.69}$ & $15.19_{-0.43}^{+0.31}$ & $150.6$\\
2021yrp & CSM & -- & -- & -- & $19.33_{-6.56}^{+10.00}$ & $19.41_{-6.50}^{+10.10}$ & $14.81_{-0.25}^{+0.35}$ & $310.4$\\
2021zcl & CSM & -- & -- & -- & $39.44_{-6.76}^{+6.56}$ & $39.44_{-6.76}^{+6.56}$ & $15.05_{-0.05}^{+0.09}$ & $184.8$\\
2022ful & CSM & -- & -- & -- & $1.17_{-0.53}^{+1.02}$ & $1.47_{-0.76}^{+1.70}$ & $15.57_{-0.15}^{+0.10}$ & $320.6$\\
2022le & CSM & -- & -- & -- & $35.56_{-11.21}^{+15.93}$ & $41.50_{-13.47}^{+20.49}$ & $15.96_{-0.14}^{+0.12}$ & $567.2$\\
2022ljr & MN & $44.50_{-0.12}^{+0.15}$ & $7.68_{-0.54}^{+0.24}$ & $4.39_{-1.94}^{+2.39}$ & -- & -- & -- & $208.8$\\
2022lxd & MN & $45.13_{-0.10}^{+0.15}$ & $7.74_{-0.35}^{+0.18}$ & $4.47_{-1.91}^{+2.09}$ & -- & -- & -- & $271.9$\\
2022npq & MN & $44.66_{-0.10}^{+0.13}$ & $7.73_{-0.32}^{+0.19}$ & $4.77_{-2.05}^{+2.18}$ & -- & -- & -- & $379.7$\\
2022pjq & CSM & -- & -- & -- & $14.72_{-12.22}^{+8.96}$ & $15.16_{-12.21}^{+9.08}$ & $14.97_{-0.49}^{+0.22}$ & $140.8$\\
2022ued & CSM & -- & -- & -- & $10.65_{-3.43}^{+4.85}$ & $10.71_{-3.39}^{+4.88}$ & $14.79_{-0.37}^{+0.29}$ & $159.4$\\
DES14S2qri & CSM & -- & -- & -- & $6.23_{-4.12}^{+7.62}$ & $14.13_{-10.06}^{+13.56}$ & $15.51_{-0.16}^{+0.14}$ & $223.6$\\
DES14X2byo & MN & $44.83_{-0.05}^{+0.07}$ & $7.82_{-0.24}^{+0.13}$ & $5.26_{-2.09}^{+1.88}$ & -- & -- & -- & $382.0$\\
DES14X3taz & CSM & -- & -- & -- & $0.91_{-0.27}^{+0.33}$ & $0.94_{-0.28}^{+0.38}$ & $15.32_{-0.15}^{+0.11}$ & $379.9$\\
DES15E2mlf & MN & $45.06_{-0.04}^{+0.04}$ & $7.80_{-0.27}^{+0.14}$ & $4.15_{-1.72}^{+2.30}$ & -- & -- & -- & $205.1$\\
DES15X1noe & MN & $44.88_{-0.06}^{+0.06}$ & $7.91_{-0.11}^{+0.06}$ & $6.00_{-1.81}^{+1.37}$ & -- & -- & -- & $420.6$\\
DES15X3hm & CSM & -- & -- & -- & $0.69_{-0.23}^{+0.33}$ & $1.18_{-0.56}^{+12.68}$ & $15.20_{-0.17}^{+0.34}$ & $449.0$\\
DES16C2aix & CSM & -- & -- & -- & $1.78_{-0.93}^{+2.09}$ & $4.19_{-2.58}^{+6.39}$ & $15.62_{-0.36}^{+0.16}$ & $481.8$\\
DES16C3dmp & CSM & -- & -- & -- & $0.21_{-0.07}^{+0.09}$ & $0.28_{-0.11}^{+0.50}$ & $14.85_{-0.12}^{+0.12}$ & $368.7$\\
DES17X1amf & CSM & -- & -- & -- & $1.16_{-0.37}^{+0.55}$ & $4.25_{-2.40}^{+29.08}$ & $15.24_{-0.19}^{+0.14}$ & $446.8$\\
DES17X1blv & MN & $44.45_{-0.22}^{+0.17}$ & $7.85_{-0.20}^{+0.11}$ & $5.38_{-2.09}^{+1.78}$ & -- & -- & -- & $393.0$\\
iPTF13ajg & CSM & -- & -- & -- & $7.15_{-1.77}^{+2.32}$ & $13.87_{-4.64}^{+14.37}$ & $15.86_{-0.07}^{+0.06}$ & $515.4$\\
iPTF13ehe & MN & $44.66_{-0.23}^{+0.25}$ & $7.68_{-0.19}^{+0.18}$ & $3.92_{-1.53}^{+2.41}$ & -- & -- & -- & $317.2$\\
iPTF15eov & CSM & -- & -- & -- & $0.31_{-0.11}^{+0.19}$ & $0.63_{-0.26}^{+4.51}$ & $14.80_{-0.10}^{+0.20}$ & $26.3$\\
iPTF16eh & CSM & -- & -- & -- & $12.89_{-3.90}^{+3.71}$ & $15.05_{-4.86}^{+19.93}$ & $15.81_{-0.08}^{+0.06}$ & $781.4$\\
LSQ12dlf & MN & $44.67_{-0.03}^{+0.04}$ & $7.27_{-0.15}^{+0.19}$ & $5.45_{-2.11}^{+1.74}$ & -- & -- & -- & $373.3$\\
LSQ14bdq & CSM & -- & -- & -- & $63.71_{-6.13}^{+7.94}$ & $64.68_{-5.97}^{+7.90}$ & $15.48_{-0.07}^{+0.07}$ & $222.6$\\
LSQ14mo & MN & $44.59_{-0.10}^{+0.14}$ & $7.07_{-0.23}^{+0.30}$ & $3.62_{-1.50}^{+2.53}$ & -- & -- & -- & $482.2$\\
OGLE15qz & MN & $45.15_{-0.09}^{+0.12}$ & $7.66_{-0.34}^{+0.24}$ & $4.31_{-2.05}^{+2.37}$ & -- & -- & -- & $299.3$\\
PS110awh & MN & $44.85_{-0.08}^{+0.10}$ & $7.74_{-0.32}^{+0.18}$ & $4.46_{-1.88}^{+2.28}$ & -- & -- & -- & $191.4$\\
PS110ky & MN & $44.97_{-0.08}^{+0.09}$ & $7.63_{-0.43}^{+0.26}$ & $4.60_{-2.15}^{+2.19}$ & -- & -- & -- & $314.9$\\
PS110pm & MN & $44.78_{-0.09}^{+0.11}$ & $7.68_{-0.42}^{+0.22}$ & $4.69_{-2.12}^{+2.19}$ & -- & -- & -- & $254.3$\\
PS111aib & MN & $44.95_{-0.16}^{+0.36}$ & $7.24_{-0.52}^{+0.39}$ & $4.19_{-1.84}^{+1.95}$ & -- & -- & -- & $600.7$\\
PS111ap & CSM & -- & -- & -- & $2.21_{-0.41}^{+0.49}$ & $2.64_{-0.64}^{+3.40}$ & $15.50_{-0.13}^{+0.07}$ & $756.7$\\
PS112bqf & CSM & -- & -- & -- & $0.39_{-0.15}^{+0.21}$ & $0.47_{-0.20}^{+0.90}$ & $14.45_{-0.47}^{+0.75}$ & $392.4$\\
PS112cil & MN & $44.46_{-0.08}^{+0.09}$ & $6.89_{-0.24}^{+0.30}$ & $3.57_{-1.54}^{+2.55}$ & -- & -- & -- & $237.2$\\
PS113or & MN & $45.07_{-0.05}^{+0.06}$ & $7.74_{-0.31}^{+0.19}$ & $4.45_{-2.02}^{+2.23}$ & -- & -- & -- & $311.2$\\
PS114bj & MN & $44.15_{-0.15}^{+0.17}$ & $7.90_{-0.09}^{+0.06}$ & $5.68_{-1.54}^{+1.51}$ & -- & -- & -- & $458.0$\\
PS15cjz & MN & $45.42_{-0.12}^{+0.13}$ & $6.69_{-0.15}^{+0.11}$ & $1.60_{-0.07}^{+0.10}$ & -- & -- & -- & $491.7$\\
PTF09atu & MN & $45.06_{-0.24}^{+0.21}$ & $7.63_{-0.50}^{+0.25}$ & $4.68_{-2.15}^{+2.22}$ & -- & -- & -- & $313.3$\\
PTF09cnd & MN & $44.93_{-0.03}^{+0.05}$ & $7.71_{-0.22}^{+0.18}$ & $4.98_{-2.03}^{+1.97}$ & -- & -- & -- & $412.1$\\
PTF12dam & CSM & -- & -- & -- & $2.52_{-0.22}^{+0.17}$ & $2.52_{-0.22}^{+0.17}$ & $15.72_{-0.01}^{+0.01}$ & $398.8$\\
PTF12mxx & MN & $45.06_{-0.22}^{+0.20}$ & $7.60_{-0.42}^{+0.27}$ & $4.32_{-2.19}^{+2.44}$ & -- & -- & -- & $420.4$\\
SNLS06D4eu & MN & $44.90_{-0.08}^{+0.12}$ & $7.78_{-0.28}^{+0.17}$ & $5.04_{-2.06}^{+1.89}$ & -- & -- & -- & $288.4$\\
SNLS07D2bv & CSM & -- & -- & -- & $0.18_{-0.07}^{+0.13}$ & $0.61_{-0.33}^{+1.25}$ & $14.43_{-0.40}^{+0.18}$ & $421.0$\\
\end{longtable}\endgroup

\end{document}